\documentclass[11pt]{article}
\usepackage[margin=1in]{geometry}
\usepackage[T1]{fontenc}
\usepackage{lmodern}
\usepackage{microtype}
\usepackage{amsmath,amssymb,amsthm,mathtools}
\usepackage{tikz}
\usepackage{subcaption}
\usepackage{enumitem}
\usepackage{authblk}
\usepackage{comment}
\usepackage[textsize=tiny]{todonotes}
\usepackage{xcolor}
\definecolor{linkblue}{RGB}{0,60,110}
\usepackage[colorlinks=true,allcolors=linkblue,hypertexnames=false]{hyperref}

\newtheorem{theorem}{Theorem}[section]
\newtheorem{lemma}[theorem]{Lemma}
\newtheorem{proposition}[theorem]{Proposition}

\newtheorem{corollary}[theorem]{Corollary}

\theoremstyle{plain}
\newtheorem*{definition}{Definition}

\usepackage{amsmath}
\usepackage{amsthm}
\usepackage{graphicx} 
\usepackage{xcolor}
\usepackage{amsfonts}
\usepackage{bm}
\usepackage{caption}
\usepackage{pifont}
\usepackage{dsfont}
\usepackage{amssymb}
\usepackage[ruled,vlined,linesnumbered]{algorithm2e}
\RestyleAlgo{ruled}
\usepackage{subcaption}
\usepackage[commandnameprefix=always]{changes}
\usepackage{todonotes,soul}
\usepackage{wrapfig}

\usepackage{mdframed}

\usepackage[normalem]{ulem}

\newcommand{\Oo}{\mathcal{O}}

\newcommand{\VOL}{\mathrm{Vol}}

\newcommand{\Ii}{\mathcal{I}}
\newcommand{\Ee}{\mathcal{E}}
\newcommand{\Bb}{\mathcal{B}}

\newcommand{\Ff}{\mathcal{F}}
\newcommand{\Dd}{\mathcal{D}}

\newcommand{\bad}{\mathrm{bad}}

\newcommand{\Op}{\overline{p}}

\newcommand{\by}{\mathbf{y}}
\newcommand{\BY}{\mathbf{Y}}
\newcommand{\bx}{\mathbf{x}}

\newcommand{\BONE}{\mathbf{1}}

\newcommand{\GOSSIP}{\textsc{GOSSIP}}

\newcommand{\E}{\mathbf{E}}
\newcommand{\pr}{\mathbf{Pr}}
\newcommand{\ONE}{\mathds{1}}
\newcommand{\RAES}{\mathrm{RAES}}

\newcommand{\trans}{\mathsf{T}}

\newcommand{\nosemic}{\renewcommand{\@endalgocfline}{\relax}}
\newcommand{\dosemic}{\renewcommand{\@endalgocfline}{\algocf@endline}}
\let\oldnl\nl
\newcommand{\nonl}{\renewcommand{\nl}{\let\nl\oldnl}}

\def\ShowComment{True}
\ifdefined\ShowComment

\else

\fi

\newboolean{short}
\setboolean{short}{false}

\newcommand{\shortOnly}[1]{\ifthenelse{\boolean{short}}{#1}{}}
\newcommand{\onlyShort}[1]{\ifthenelse{\boolean{short}}{}{#1}}
\newcommand{\longOnly}[1]{\ifthenelse{\boolean{short}}{}{#1}}
\newcommand{\onlyLong}[1]{\ifthenelse{\boolean{short}}{}{#1}}
\title{Extracting Bounded-Degree Expanders from Dense Irregular Hosts with Near-Uniform Sampling}
\newcommand{\authorentry}[2]{%
  \begin{minipage}[t]{0.32\textwidth}
    \centering
    {\large #1\par}
    \vspace{2pt}
    {\small #2\par}
  \end{minipage}%
}

\author{%
  \begin{minipage}{0.86\textwidth}
    \centering
    \authorentry{Antonio Cruciani}{Aalto University}\hfill
  \end{minipage}%
}
\date{}

\begin{document}
\pagenumbering{gobble}
\maketitle

\begin{abstract}
	Becchetti et al.\ [SODA 2020] introduced RAES, a randomized
	distributed protocol in which each vertex seeks $d$ outgoing links
	and accepts at most $cd$ incoming links. They proved that RAES
	constructs a spanning expander on dense regular hosts whose second
	adjacency eigenvalue is a sufficiently small fraction of their degree.
	We show that linear minimum degree and constant conductance suffice.
	For every fixed $\alpha,h>0$ and every $n$-vertex host $G$ with
	$\delta(G)\ge\alpha n$ and $\Phi(G)\ge h$, there are constants $c,d$
	depending only on $\alpha$ and $h$ such that, with high probability,
	RAES terminates in $\Oo(\log n)$ rounds using $\Oo(n)$ requests,
	and its accepted links form a bounded-degree spanning expander.
    The minimum-degree assumption
	is necessary in the worst case. We construct dense irregular hosts
	of constant conductance and sublinear minimum degree on which
	fixed-parameter RAES cannot terminate.
	
	Moreover, our results hold under adaptive neighbor sampling. Before
	each round, an adversary may use the entire execution history to
	choose a distribution for each pending connection request. Requests then sample
	independently from their assigned distributions. Suppose that a
	request from $u$ selects each neighbor $v$ with probability at most
	$(1+\varepsilon)/\deg_G(u)$. For $0<h<1$ and every fixed
	$0\le\varepsilon<h/(1-h)$, the same expansion and round complexity
	guarantees hold with $d$ and $c$ constants depending also on $\varepsilon$.
	We show that this threshold is tight on a family of dense regular hosts.
\end{abstract}
\thispagestyle{empty}

\vfill
\newpage
\tableofcontents
\newpage
\pagenumbering{arabic}
\section{Introduction}
A dense communication network can offer many links across every cut,
but using every link even once can require $\Theta(n^2)$ messages.
This motivates a basic question in distributed computing and
peer-to-peer networks: given a \emph{dense} network, can the vertices select only a few of their
links while preserving connectivity across cuts and low diameter? 
One way to achieve this goal is to \emph{find} a bounded-degree spanning
expander inside the given dense network. 
In decentralized peer-to-peer networks, nodes have no global view
of the network, operate with limited computational resources and typically initiate only a few connection requests per
round. Thus, the challenge is to design a lightweight distribured protocol that lets the nodes build such an expander using only $\Oo(n)$ connection requests in total.

Becchetti et al.~\cite{Becchetti_soda_2020} addressed this problem
by introducing $\RAES$\footnote{\underline{R}equest a link, then
 \underline{A}ccept if \underline{E}nough \underline{S}pace.},
a  randomized distributed protocol in which each vertex aims to establish $d$ outgoing links and accepts at most
$cd$ incoming links, where $c$ and $d$ are fixed positive integers.
In each round, a vertex sends one request for each outgoing link it
still needs, choosing a neighbor independently and uniformly for each
request. A receiver accepts the entire batch if doing so keeps its
total number of incoming links at most $cd$. Otherwise, it rejects
the batch, and the senders try again in the next round.
This rule bounds the degree of every vertex by $(c+1)d$.
They proved that if the host graph $G$ (on which the protocol is ran) is $\Delta$-regular with $\Delta=\alpha n$ for a constant $\alpha>0$ and normalized second largest eigenvalue
$\lambda_2(G)/\Delta$ is sufficiently small, then, for suitable
constants $c$ and $d$, $\RAES$ constructs a spanning expander in
$\Oo(\log n)$ rounds using $\Oo(n)$ requests, with high probability. 

Becchetti et al.~\cite{Becchetti_soda_2020} identified irregular hosts
as a direction for further work. The difficulty is that conductance
weights each vertex by its degree, while $\RAES$ gives every vertex
the same number of outgoing links to build. A high-degree vertex
may consider many edges across a cut but can select only
$d$ of its neighbors. Even a proposal that crosses the cut may be rejected if too many
requests reach its destination. Thus a question we answer in this paper is the following: under what conditions on the host
does $\RAES$ still extract a bounded-degree spanning expander using
only $\Oo(n)$ connection requests?

We show that linear minimum degree and constant conductance suffice. 
Let $G$ be an $n$-vertex graph with minimum degree $\delta(G)\ge\alpha n$ and conductance
$\Phi(G)\ge h$, where $\alpha,h>0$ are fixed constants. For suitable
constants $c$ and $d$ depending only on $\alpha$ and $h$, $\RAES$
constructs a bounded-degree spanning expander in $\Oo(\log n)$ rounds
using $\Oo(n)$ connection requests, with high probability.

The minimum-degree assumption is necessary for this guarantee in the
worst case. We construct dense hosts of constant conductance and
minimum degree $\Theta(n/\log n)$ that contain a bounded-degree
spanning expander and admit an execution in which every request is
accepted in the first round. Yet, for fixed $c$ and $d$, with high
probability uniform $\RAES$ either fails to terminate or requires
$\Omega(n^2/\log n)$ requests and $\Omega(n/\log n)$ rounds to
complete.

Our analysis starts from a question about a single proposal. If we
choose a vertex uniformly from a set $S$ and then choose one of its
neighbors uniformly, how likely are we to leave $S$? Under our host
assumptions, this probability is at least $\alpha h$ whenever
$1\le |S|\le n/2$, even though some vertices in $S$ may have no
neighbor outside it. We show how to pass from this average over
connection proposals to a guarantee on accepted links: despite batch
rejections and repeated attempts, enough links cross every cut.

This point of view also lets us study biased neighbor selection. 
In a peer-to-peer network, for example, a vertex may be less likely to
contact a peer that recently rejected its request. 
To model this phenomenon, we consider an adversary that uses the entire history before each round to choose a
sampling distribution for each pending request. 
We study the setting in which a request from a node $u$ may select any given neighbor with probability at most $(1+\varepsilon)/\deg_G(u)$.
Furthermore, we show that for $0<h<1$ and every fixed $\varepsilon<h/(1-h)$, suitable constants
$c$ and $d$ still give a bounded-degree spanning expander in
$\Oo(\log n)$ rounds using $\Oo(n)$ requests, with high probability.

We show that our results are tight by constructing a family of dense regular graphs (which lie outside the spectral hypothesis of Becchetti et
al.~\cite{Becchetti_soda_2020}) on which, under uniform sampling, our results guarantee that $\RAES$
extracts a spanning expander with high probability on these hosts. At the same time, using the same graph family we show that the strict inequality in the bias
threshold is necessary. Indeed, for $h=1/5$ and $\varepsilon=h/(1-h)=1/4$,  there exists an admissible fixed sampling rule under which $\RAES$ cannot extract a connected spanning graph.

Finally, we give a direct probabilistic proof of expansion in the dense
regular setting of Becchetti et al.~\cite{Becchetti_soda_2020} without
using encoding arguments~\cite{encoding_arguments}. For $d\ge 44$, our proof permits the choice
$c=\lceil 1300/\alpha\rceil$, which gives maximum degree $\Oo(d/\alpha)$.
The sufficient bound on $c$ in the original analysis grows exponentially
with $d$.
\section{Related work}

Becchetti et al.~\cite{Becchetti_soda_2020} introduced the $\RAES$ protocol to
extract a bounded-degree spanning expander from a dense regular host.
For a $\Delta$-regular graph with $\Delta=\alpha n$ and sufficiently
small $\lambda_2(G)/\Delta$, they prove that $\RAES$ constructs such
an expander in $\Oo(\log n)$ rounds using $\Oo(n)$ requests, with
high probability. Their expansion proof uses an encoding
argument~\cite{encoding_arguments}: the random choices that produce
a cut with too few accepted links can be described using fewer bits.
The time and request bounds also follow from work on load balancing
by Clementi, Natale, and Ziccardi~\cite{ClementiNZ21}. They analyze
$\RAES$ on bipartite client--server graphs where the minimum client
degree is $\Omega(\log^2 n)$ and the maximum server degree is at most
a constant times the minimum client degree. Their bounds apply to our
dense irregular hosts under uniform sampling by treating each vertex
as both a client and a server. The remaining question is whether
enough of the accepted links cross every cut.

Other algorithms also construct bounded-degree spanning expanders.
Bansal, Svensson, and Trevisan~\cite{BansalST19} give a randomized
polynomial-time algorithm for constructing unweighted sparsifiers
with additive cut error. Their cut bound yields a bounded-degree
spanning expander on any regular graph of constant conductance,
including sparse graphs, and implies the same conclusion for the
dense irregular hosts considered here. In the distributed setting,
Ghaffari and Wang~\cite[Corollary~1.8]{GW24} give a randomized
$\Oo(\log^* n)$-round construction in the \textsc{CONGEST} model
for dense regular hosts of constant conductance. Our result shows
that the local $\RAES$ rule achieves expansion on dense irregular
hosts using $\Oo(n)$ connection requests.

A separate line of work asks whether expansion persists as vertices
join and leave. Becchetti et al.~\cite{BCPTZ21} study a streaming
model in which one vertex joins per round and stays for $n$ rounds.
When vertices replace lost outgoing links by sampling uniformly from
the current vertex set, they show that, for sufficiently large
constant outdegree, the graph at any fixed round after initialization
has constant vertex expansion with high probability. Angileri et
al.~\cite{ACNSZ26} study the same churn model with the receiver
capacity bound of $\RAES$. For suitable constant parameters and each
fixed $t\ge 2n$, they prove that, with high probability, the graph
at time $t$ contains an induced subgraph on $n-\Oo(\log n)$ vertices
with constant vertex expansion. Their Lemma~8 bounds the probability
that a collection of links all end in a prescribed set $P$. The proof
uses uniform sampling from all other current vertices. On a fixed
host, even a uniform proposal from $u$ lands in $P$ with probability
$|N_G(u)\cap P|/\deg_G(u)$, which can equal one even when
$|P|\le n/2$. Our analysis takes into account this dependence
and also allows the sampling distribution to depend on past requests
and rejections.

Cruciani and Pasquale~\cite{CrucianiP23} investigate random edges
failures and node churn experimentally. Across a range of parameter
choices, their simulations give flooding times consistent with
logarithmic growth in the network size. For adversarial churn,
Cruciani~\cite{Cruciani26} analyzes a variant of $\RAES$ in which
vertices periodically refresh their connections by sampling new neghbors from the
current vertex set. Even when an oblivious adversary replaces
$\Oo(n/\log n)$ vertices per round, the protocol maintains, with
high probability, a bounded-degree expander on $n-o(n)$ vertices
in every round.
\section{Preliminaries and main results}
\label{sec:main-results}
In this section we introduce the concepts that will be discussed in this paper. For any $n\geq 1$ we use the notation $[n] = \{1,2,3,\dots,n\}$.

\medskip
\noindent\textbf{Graph concepts.} Given an undirected graph $G= (V,E)$ and a set of nodes $S\subseteq V$ we define the \emph{volume} of the set $S$ as the sum of the degrees of the nodes within the set, i.e., $\VOL_G(S) = \sum_{u\in S}\deg_G(u)$, sometimes we will alternate $\deg_G(u)$ with $d_u$. Throughout the paper we will use $\delta(G)$ to denote the minimum degree in $G$.
\begin{definition}\label{def:c_d_regular_graph}
A graph $G= (V,E)$ is $(\alpha,\beta)$-regular for $\alpha\leq \beta$ if each node $v\in V$ has a degree $\alpha\leq \deg_G(u)\leq \beta$.
\end{definition}

\medskip
\noindent For any two subsets $S,T\subseteq V$ we define the number of edges with one endpoint in $S$ and the other one in $T$ as $|E_G(S,T)|$. For every nonempty proper subset $S\subset V$, we define its conductance as
\[
\Phi_G(S)=
\frac{|E_G(S,V\setminus S)|}
{\min\{\VOL_G(S),\VOL_G(V\setminus S)\}}.
\]
And the conductance of the graph:
\[
\Phi(G)=
\min_{\varnothing\neq S\subsetneq V}\Phi_G(S).
\]
We call a graph a bounded-degree expander if its maximum degree is $\Oo(1)$ and its conductance is $\Omega(1)$.

\medskip
\noindent Let $A_G$ denote the adjacency matrix of $G$, and order its eigenvalues as
$\lambda_1(G)\ge\lambda_2(G)\ge\cdots\ge\lambda_n(G)$.
we define $\lambda^\star=\max\{0,\lambda_2(G)\}$. When $G$ is $\Delta$-regular, the all-ones vector $\BONE$
is an eigenvector of $A_G$ with eigenvalue $\Delta=\lambda_1(G)$. Consequently, for every vector $\bx\in\mathbb{R}^n$ orthogonal to $\BONE$, and $\bx^{\trans}A_G\bx \leq \lambda_2(G)\|\bx\|_2^2 \le \lambda^\star\|\bx\|_2^2$. In what follows, when clear from the context, we will drop the subscript $G$ when referring to properties of the host graph, and keep the subscript in all the other cases.

\medskip
\noindent\textbf{The RAES Protocol~\cite{Becchetti_soda_2020}.}
Algorithm~\ref{algo:raes} describes the RAES protocol proposed by Becchetti et al.
In Section~\ref{sec:near-uniform}, we consider an extension of the protocol in which for each slot we allow the sampling distribution to be non-uniform and 
to depend on the history before its next proposal.

\noindent Each vertex $v$ has $d$ labeled outgoing \emph{slots}, indexed by
$(v,j)$ for $j\in[d]$. Each slot represents one outgoing link that
$v$ must establish. Initially, all slots are \emph{pending}.
In the uniform protocol, each pending slot draws a fresh neighbor
independently and uniformly, with replacement, and sends a request to
that neighbor. In the adaptive variant the draws in each round are
independent conditional on the past and the slot distributions chosen
for that round (see Section~\ref{sec:near-uniform}).

\noindent Each vertex can accept at most $cd$ incoming requests over the
entire execution. In the acceptance phase of each round (i.e., Phase 2 in Algorithm~\ref{algo:raes}), a vertex
$u$ accepts all requests received in that round if their number
is at most its remaining incoming capacity, $cd-d_u^{\mathrm{in}}$;
otherwise, it rejects all of them.
Thus, a vertex may reject requests even when it has unused capacity.
Each accepted request establishes a directed link and fills the
slot that generated it, which sends no further requests.
Rejected requests leave their slots pending, and previously
established links are settled and never changed.

\noindent The protocol terminates when every vertex has established its $d$
outgoing links. Let $H$ be the undirected multigraph obtained by
forgetting the orientation of each accepted link and keeping all
copies. Degrees, cut sizes, and volumes in $H$ count edges with
multiplicity. Since every vertex originates exactly $d$ links and
receives at most $cd$, we have each node in $V$ has degree  $d\le \deg_H(v)\le(c+1)d$.

\noindent Now, let $F\subseteq G$ be the simple spanning subgraph obtained by keeping
one copy of each edge of $H$. Each edge $\{u,v\}$ has multiplicity
at most $2d$ in $H$, since at most $d$ copies can originate at each
endpoint. Thus every cut of $F$ keeps at least a $1/(2d)$ fraction
of the edges crossing the same cut in $H$. Moreover,
$\VOL_F(S)\le\VOL_H(S)$ for every $S\subseteq V$. It follows that
\begin{equation}
	\Phi(F)\ge\frac{\Phi(H)}{2d}.
	\label{eq:simple-support-conductance}
\end{equation}
Since $c$ and $d$ are fixed constants, whenever $H$ has constant conductance,
$F$ is a bounded-degree spanning expander. 

\begin{algorithm}[htbp]
	\DontPrintSemicolon
	\SetKwFor{ForEach}{for each}{do}{end for}
	\SetKwComment{Comment}{$\triangleright$\ }{}
	
	\caption{$\RAES(n,d,c)$~\cite{Becchetti_soda_2020}}\label{algo:raes}
	
	$H =$ empty directed graph over the node set $V$\;
	
	\While{$H$ has nodes of outdegree $< d$}{
		\textsc{Phase 1}:
		\Comment*[r]{$d_v^{\mathrm{out}}$: current outdegree of $v$ in $H$}
		
		\ForEach{node $v \in V$}{
			$v$ draws $d-d_v^{\mathrm{out}}$ neighbors independently and uniformly
			from $N_G(v)$, with replacement\;
			$v$ submits a connection request to each of them\;
		}
		
		\textsc{Phase 2}:
		\Comment*[r]{$d_v^{\mathrm{in}}$: current indegree of $v$ in $H$}
		
		\ForEach{node $v \in V$}{
			\eIf{$v$ received $\leq cd-d_v^{\mathrm{in}}$
				connection requests in the previous phase}{
				$v$ accepts all of them and the corresponding
				directed links are added to $H$\;
			}{
				$v$ rejects all connection requests received
				in Phase 1\;
			}
		}
	}
	Replace each directed link by an undirected one, retaining all copies\;
	\Return{$H$}\;
\end{algorithm}

\noindent We first study uniform neighbor sampling on dense hosts of
constant conductance.
\begin{theorem}\label{thm:irregular-multigraph-expansion}
Let $G$ be a simple graph on $n\ge4$ vertices with
$\delta(G)\ge\alpha n$ and $\Phi(G)\ge h$, where $\alpha,h\in(0,1]$
are fixed. Set $\kappa=\alpha h$. For fixed positive integers
\[
  c\ge\frac{65}{\alpha\kappa},
  \qquad d\ge\frac{264}{\kappa}\ln\left(\frac{64}{\alpha^2}\right),
\]
uniform $\RAES$ produces a multigraph $H$ with
$d\le\deg_H(v)\le(c+1)d$ for every vertex and
$\Phi(H)\ge\kappa/(8-\kappa)$ with probability at least $1-n^{-13}$.
\end{theorem}
\noindent We point out that the analysis in~\cite{Becchetti_soda_2020} for the dense-regular setting does not automatically extend to hosts satisfying only $\delta(G)\ge\alpha n$.
Although this condition places the host in the same density regime, their theorem also relies on regularity and a strong spectral assumption.
Moreover, adding edges does not necessarily improve the probability that a request crosses a given cut: for $u\in S$, this probability is
\[
\frac{|N_G(u)\setminus S|}{\deg_G(u)},
\]
which can decrease when additional neighbors of $u$ lie inside $S$.
Thus, a minimum-degree lower bound cannot simply replace the common degree in the results in~\cite{Becchetti_soda_2020}.
For adaptive sampling, let $\Dd_i^{(t)}$ be the law chosen for pending
slot $i$ at the beginning of round $t$, before the current draws.
The choices may depend on the entire past.

\begin{theorem}\label{thm:near-uniform-multigraph-expansion}
Under the host and parameter assumptions of
Theorem~\ref{thm:irregular-multigraph-expansion}, suppose that
$\Dd_i^{(t)}(v)\le(1+\varepsilon)/\deg_G(v_i)$ almost surely for
every round, every pending slot $i$ at source $v_i$, and every
$v\in N_G(v_i)$. If $0\le\varepsilon\le h/4$, then the accepted
multigraph $H$ satisfies $d\le\deg_H(v)\le(c+1)d$ for every vertex
and $\Phi(H)\ge\kappa/(8-\kappa)$ with probability at least $1-n^{-13}$.
\end{theorem}
\noindent Under both uniform sampling and adaptive sampling with $0\le\varepsilon\le h/4$, the expansion guarantee for $H$, completion in $\Oo(\log n)$ rounds, and a total of $\Oo(n)$ requests hold simultaneously with probability $1-\Oo(n^{-3})$ (Corollary~\ref{cor:dense-hosts} and Theorem~\ref{thm:near-uniform}). 
A wider range of sampling biases is possible when $c$ and $d$ may
also depend on $\varepsilon$. 
Put $\beta=\alpha[1-(1+\varepsilon)(1-h)]$. 
Whenever $\beta>0$, Corollary~\ref{cor:adaptive-bias-threshold} gives fixed parameters for which $\Phi(H)\ge\beta/(8-\beta)$, with the same round and request bounds. For $0<h<1$, the condition $\beta>0$ is equivalent to $\varepsilon<h/(1-h)$.

\medskip
\noindent Finally, we use our techniques to give a simpler proof of the results in~\cite{Becchetti_soda_2020} that does not use encoding arguments.
\begin{theorem}\label{thm:regular-multigraph-expansion}
	Let $G$ be a simple $\Delta$-regular graph on $n\geq 4$
	vertices, where $\Delta=\alpha n$ and $\alpha\in(0,1]$ such that $\lambda^\star\le{(\alpha^2\Delta)}/{100}$. Let $c,d$ be positive integers such that $d\ge44$ and, $c\ge{1300}/{\alpha}$. Then $\RAES(n,d,c)$ on $G$ produces a multigraph $H$ where  $d\le\deg_H(v)\le(c+1)d$ for each $v\in V$ and for which with probability at least $1-n^{-13}$, we have $\Phi(H)\ge1/199$.
\end{theorem}
\noindent For uniform sampling, Corollary~\ref{cor:raes-distributed-runtime}
gives the time and message bounds in synchronous \textsc{LOCAL},
\textsc{CONGEST}, and uniform $\GOSSIP$\footnote{In which each node has a fan-out of $d$ calls at each round. In other words, each node can send up to $d$ messages to randomly chosen neighbors.} models.
\begin{corollary}
	\label{cor:raes-distributed-runtime}
	$\RAES(n,d,c)$ completes within $\Oo(\log n)$
	communication rounds and exchanges $\Oo(n)$ messages in total,
	with high probability, in each of the synchronous \textsc{LOCAL},
	\textsc{CONGEST}, and uniform $\GOSSIP$ models.
\end{corollary}

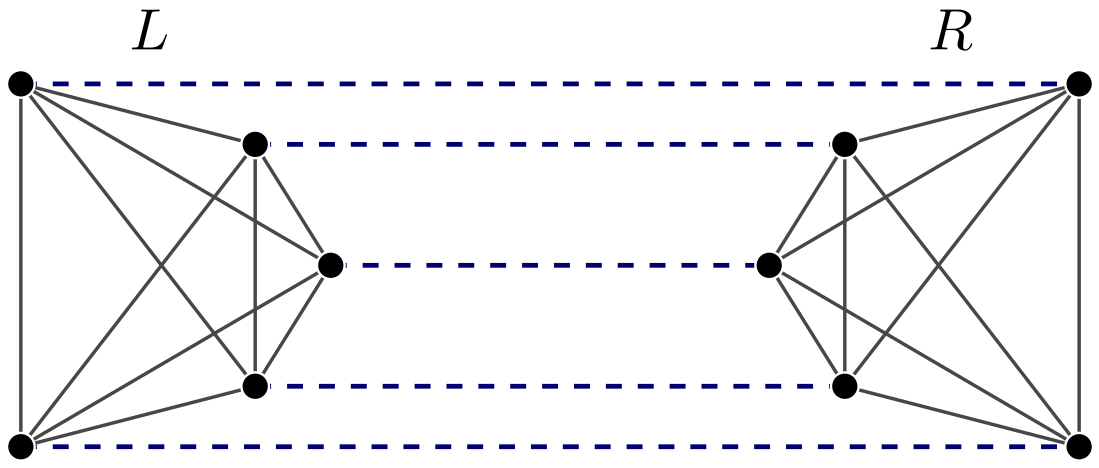
\begin{figure}[htbp]
	\centering
	\begin{tikzpicture}[
		clique edge/.style={draw=black!72, line width=0.65pt},
		matching edge/.style={draw=blue!45!black, line width=0.9pt, dashed},
		vertex/.style={circle, fill=black, draw=white, line width=0.45pt,
			inner sep=0pt, minimum size=5.2pt}
		]
		\foreach \i/\x/\y in {1/3.50/1.20, 2/1.95/0.80, 3/1.45/0,
			4/1.95/-0.80, 5/3.50/-1.20} {
			\coordinate (L\i) at (-\x,\y);
			\coordinate (R\i) at ( \x,\y);
		}
		
		\foreach \side in {L,R} {
			\foreach \i in {1,...,4} {
				\foreach \j in {1,...,5} {
					\ifnum\i<\j\relax
					\draw[clique edge] (\side\i) -- (\side\j);
					\fi
				}
			}
		}
		\foreach \i in {1,...,5} {
			\draw[matching edge] (L\i) -- (R\i);
			\foreach \side in {L,R} {
				\node[vertex] at (\side\i) {};
			}
		}
		\node at (-2.65,1.56) {$L$};
		\node at ( 2.65,1.56) {$R$};
	\end{tikzpicture}
	\caption{Two copies of $K_5$ joined by a perfect matching (dashed).
		Each vertex has one neighbor across the cut and four in its own
		clique, giving $h=1/5$. At $\varepsilon=1/4$, each slot can
		assign probability $1/4$ to each internal neighbor and zero to
		its matching edge.}
	\label{fig:two-cliques}
\end{figure}

\medskip\noindent\textbf{A two-clique example.}
Even among dense regular hosts, Theorem~\ref{thm:irregular-multigraph-expansion}
applies to graphs outside the spectral regime of the original $\RAES$
expansion theorem of Becchetti et al.~\cite[Theorem~2.2]{Becchetti_soda_2020}.
To see this, take two disjoint $m$-cliques $L$ and $R$, with $m\ge4$,
and join them by a simple $k$-regular bipartite graph, where
$1\le k\le m$. For instance, label each clique by
$\mathbb{Z}/m\mathbb{Z}$ and join vertex $i$ in $L$ to vertices
$i,i+1,\ldots,i+k-1$ in $R$, with indices taken modulo $m$.
The resulting host is $\Delta$-regular on $n=2m$ vertices, with
$\Delta=m-1+k\ge n/2$. Figure~\ref{fig:two-cliques} illustrates
the case $m=5$ and $k=1$. The cut $(L,R)$ has conductance $k/\Delta$, since each vertex has
exactly $k$ neighbors in the other clique. This cut attains the
minimum. Indeed, for any nonempty set $S$ with $|S|\le m$, each
vertex in $S$ has at most $|S|-1$ neighbors in $S$ and hence at
least $\Delta-(|S|-1)\ge k$ neighbors outside $S$. By regularity,
$\Phi_G(S)\ge k/\Delta$, so $h=\Phi(G)=k/\Delta$. Now consider the
vector that equals $1$ on $L$ and $-1$ on $R$. It is orthogonal
to the all-ones vector and has adjacency eigenvalue $m-1-k$.
Consequently,
\[
\frac{\lambda_2(G)}{\Delta}
\ge \frac{m-1-k}{\Delta}
= 1-2h.
\]
Fixing an integer $\ell\ge2$ and taking $m=\ell k+1$ as $k$ grows
therefore gives arbitrarily large hosts of constant conductance
$h=1/(\ell+1)$. Their normalized second eigenvalue is at least
$(\ell-1)/(\ell+1)\ge1/3$, and this lower bound approaches one as
$\ell$ grows. These hosts violate the spectral hypothesis of
Theorem~\ref{thm:regular-multigraph-expansion}, while
Theorem~\ref{thm:irregular-multigraph-expansion} guarantees expansion
under uniform sampling.

\medskip
\noindent The same cut explains why the admissible sampling bias depends on
$h$. A uniform proposal crosses between the cliques with probability
$h$. Under the bound $\Dd_u(v)\le(1+\varepsilon)/\Delta$, the probability that a vertex can assign to its $m-1$ internal neighbors is at most
\[
(m-1)\frac{1+\varepsilon}{\Delta}
=(1+\varepsilon)(1-h).
\]
Thus a sampler can suppress every crossing proposal exactly when
$\varepsilon\ge h/(1-h)=k/(m-1)$. Now, fix $c$ and $d$ satisfying the parameter bounds of
Theorem~\ref{thm:near-uniform-multigraph-expansion} for $\alpha=1/2$
and this value of $h$. At $\varepsilon=h/(1-h)$, let each slot
sample independently and uniformly within its own clique. The protocol
then runs separately on the two copies of $K_m$. Since each clique has
minimum degree $m-1\ge m/2$ and $c>4$, Lemma~\ref{lem:irregular-runtime-work}
gives almost-sure completion on each clique. The resulting graph has
no edge across $(L,R)$ and hence has conductance zero. Together with
Corollary~\ref{cor:adaptive-bias-threshold}, this gives a matching
threshold on the family. For example, at $h=1/5$ every fixed
$\varepsilon<1/4$ is admissible with suitable parameters, and at
$\varepsilon=1/4$ the fixed sampler above disconnects the output.

\section{Technical overview}
\label{sec:technical-overview}

Fix a set $S\subseteq V$ with $1\le |S|\le n/2$. Suppose we choose
a vertex uniformly from $S$ and then choose one of its neighbors
uniformly. If $\delta(G)\ge\alpha n$ and $\Phi(G)\ge h$, the
probability that this proposal leaves $S$ is at least $\alpha h$
(Lemma~\ref{lem:average-escape}). This is an average over the
vertices of $S$. An individual vertex may have all its neighbors
inside $S$.

\noindent To prove expansion, we need a corresponding guarantee for the
links that $\RAES$ actually accepts. A proposal that crosses the
cut can reach an overloaded receiver and be rejected together with
other proposals. Its slot then tries again and may eventually be
accepted inside $S$. Our analysis follows slots through these
retries to show that a constant fraction of the $d|S|$ slots
originating in $S$ are accepted outside it.

\medskip\noindent
\textbf{Where is a slot eventually accepted?}
We first consider a single round under uniform sampling. Fix the
history and choose a set $R$ of pending slots before revealing any
current proposals. Then reveal the destinations of all proposals
outside $R$, and denote the resulting information by $\Ii$.
The proposals from $R$ are still independent. Only a small fraction
of receivers can already be close to capacity, since previously
accepted links and the exposed proposals together account for at
most $nd$ slots. At any other receiver, rejection requires many
slots from $R$ to choose that same destination.
Lemma~\ref{lemma:slot_capacity} uses these observations to show that
\begin{equation}
	\pr\bigl(\text{every request from $R$ is rejected}\mid\Ii\bigr)
	\le q^{|R|},
	\qquad q=\frac{13}{\alpha c}<1.
	\label{overview:rej_bound}
\end{equation}

\noindent The conditioning in~\eqref{overview:rej_bound} is what lets us
follow several slots across rounds. Before execution, fix a
collection $I$ of slots and a target set $B_i$ for each $i\in I$.
If $v_i$ is the source of slot $i$, write
$p_i=|N_G(v_i)\cap B_i|/\deg_G(v_i)$ for the probability that a
fresh proposal reaches its target. Lemma~\ref{lem:endpoints} gives
\begin{equation}
	\pr\bigl(\text{every slot $i\in I$ is eventually accepted in $B_i$}\bigr)
	\le \prod_{i\in I}\frac{p_i}{1-q}.
	\label{overview:rej_submartingale}
\end{equation}
Thus retries cost a factor of at most $1/(1-q)$ per selected slot,
even when the slots are accepted in different rounds.

\noindent To see why the factors multiply, give slot $i$ weight $p_i/(1-q)$
while it is pending, weight $1$ after acceptance in $B_i$, and
weight $0$ after acceptance elsewhere. Consider the product of
these weights. In one round, some of the pending slots may be
rejected while the others propose into their targets. For any
chosen group of rejections, exposing all proposals outside that
group fixes the other slots' target indicators. Bound
\eqref{overview:rej_bound} still applies under precisely this
conditioning. Summing over the possible groups shows that the
product is a supermartingale, which yields
\eqref{overview:rej_submartingale}.

\medskip\noindent
\textbf{From accepted destinations to expansion.}
Write $s=|S|$ and take $B_i=S$ for slots originating in $S$.
Two properties of the host now enter the argument. For small
sets, every source has at least $\alpha n$ neighbors and at most
$s$ of them lie in $S$. If too many slots are accepted inside
$S$, then some large collection of slots must all have their
endpoints there. We sum~\eqref{overview:rej_submartingale} over
these collections. Maclaurin's inequality bounds the resulting
sum of products in terms of the average of their factors. The
bound becomes stronger as $s/n$ decreases, which allows us to
sum over the $\binom{n}{s}$ possible sets.

\noindent For larger sets, we use the average escape probability $\alpha h$.
Choosing $c$ sufficiently large keeps the average of the factors
$p_i/(1-q)$ bounded away from one. Let $X$ count the slots from
$S$ eventually accepted inside $S$. The observation that $2^X$
counts all subsets of these slots lets us apply
\eqref{overview:rej_submartingale} to bound $\E[2^X]$. This gives
an exponentially small probability in $ds$ that too few accepted
links leave $S$. Together, the two estimates show that, with high
probability, a constant fraction of the outgoing links crosses
every cut. Counting these links in the undirected multigraph gives
constant conductance. In the regular setting of
Becchetti et al.~\cite{Becchetti_soda_2020}, the spectral hypothesis
gives the stronger upper bound $\sqrt{s/n}$ on the average
probability of staying in $S$. The same endpoint argument then
proves expansion for $d\ge44$.

\medskip\noindent
\textbf{Why the argument tolerates adaptive sampling.}
After a rejection, a slot may use a different distribution on its
next attempt. We therefore need estimates that remain valid after
every history. Put $\rho=1+\varepsilon$. Once the past and the
current sampling laws are fixed, the proposals are independent,
and each neighbor of $u$ has probability at most $\rho/\deg_G(u)$.
Thus any assignment of destinations to $R$ is at most
$\rho^{|R|}$ times as likely as under uniform sampling. The
one-round rejection bound holds with $q_\rho=\rho q$. Likewise,
$\min\{1,\rho|N_G(u)\cap B|/\deg_G(u)\}$ bounds the probability
of proposing into a fixed target $B$ on every attempt. These
history-independent bounds let us keep the same weight for a
pending slot throughout its retries.

\noindent To determine how much escape survives the bias, choose the side
$S$ of smaller \emph{host volume}. At least an $h$ fraction of
the edge incidences on that side cross the cut. The sampling
bound and the degree bounds then give an average escape
probability of at least $\alpha[1-\rho(1-h)]$ over the vertices
of $S$. For $0<h<1$, this quantity is positive whenever
$\varepsilon<h/(1-h)$. We can therefore choose $c$ and $d$ so
that enough accepted links cross every cut. On the two-clique
family, equality allows a fixed sampler to put all its mass
inside each vertex's own clique, so every accepted link stays
on its original side.

\medskip\noindent
\textbf{Workload and the role of minimum degree.}
The single-slot rejection estimate gives geometric decay in the
expected number of pending slots and hence completion in
$\Oo(\log n)$ rounds with high probability. To obtain $\Oo(n)$
total requests with high probability, we also use the retirement
of a constant fraction of the pending slots in each round with
many slots left. This follows by bounded differences, since changing
one proposal affects only its old and new receivers.

\noindent The lower bound in Section~\ref{sec:sublinear} shows where this
argument can fail. Half the vertices share a set of $k=o(n)$
neighbors whose total capacity is too small to accept all their
requests. Adding a bounded-degree spanning expander and a perfect
matching makes completion possible even in one round, but gives
each of these vertices only $\Oo(1)$ neighbors outside the shared
set. Under uniform sampling, a request finds such a neighbor with
probability $\Oo(1/k)$, while $\Omega(n)$ requests must be accepted
outside the shared set. With high probability, $\RAES$ therefore
either fails to terminate or uses $\Omega(nk)$ requests and takes
$\Omega(k)$ rounds to complete.
\section{Extracting expanders from dense irregular host with constant conductance}\label{sec:non-regular}
In this section we analyze RAES on dense non regular host graphs. Let $G$ be a simple graph on $n$ vertices satisfying $\delta(G)\geq\alpha n$ and $\Phi(G)\geq h$, where $\alpha,h\in(0,1]$ are fixed constants and $\delta(G)$ is the minimum degree.
We show that suitable constants $c$ and $d$, depending only on $\alpha$ and $h$, suffice to extract a bounded-degree expander with high probability.

\medskip\noindent
Fix a set $S\subseteq V$ with $1\le |S|\le n/2$. Our goal is to show
that a constant fraction of the $d|S|$ slots originating in $S$ are
eventually accepted outside $S$. A slot may make several proposals
before one is accepted, and slots that contact the same receiver may
be rejected together. To keep track of these dependencies, we use
Lemma~\ref{lem:endpoints}. For $u\in S$, let
\[
p_u(S)=\frac{|N_G(u)\cap S|}{\deg_G(u)}
\]
be the probability that a fresh proposal from $u$ stays in $S$.
For any collection $I$ of slots fixed before the execution, with
sources $v_i\in S$, the lemma gives
\[
\pr\bigl(\text{every slot in $I$ is eventually accepted inside $S$}\bigr)
\le \frac{1}{(1-q)^{|I|}}\prod_{i\in I}p_{v_i}(S),
\qquad q=\frac{13}{\alpha c}<1.
\]
The product is exactly the probability that all the selected slots
propose inside $S$ on their first attempt. The lemma allows a factor
of $1/(1-q)$ per slot to account for retries, even when the slots are
accepted in different rounds.

If too few accepted links leave $S$, then many of the $d|S|$ slots
originating in $S$ must be accepted inside $S$. To bound the
probability of this event, we apply Lemma~\ref{lem:endpoints} to
collections of slots and sum over the possible choices. This is where
the average of the probabilities $p_u(S)$ enters the argument.
Since each vertex in $S$ owns exactly $d$ slots, the average over
all $d|S|$ slots is precisely
\[
\frac{1}{|S|}\sum_{u\in S} p_u(S).
\]
Its complement is the probability that a uniformly chosen vertex
of $S$ proposes to a neighbor outside $S$. The following lemma
shows that this average escape probability is at least $h\alpha$,
even though an individual vertex may have all its neighbors in $S$.
\begin{lemma}
	\label{lem:average-escape}
	Let $G$ be a simple graph on $n$ vertices satisfying
	$\delta(G)\ge\alpha n$ and $\Phi(G)\ge h$, where
	$\alpha,h\in(0,1]$.
	For every set $S\subseteq V$ of size $1\leq |S|\le n/2$ it holds,
	\[
	\frac{1}{|S|}
	\sum_{u\in S}
	\frac{|N_G(u)\setminus S|}{\deg_G(u)}
	\ge h\alpha.
	\]
\end{lemma}

\begin{proof}
	Let us pick a set $S\subseteq V$ with $s=|S|\le n/2$ and $s\geq 1$.
	By the definition of conductance,
	$|E(S,V\setminus S)|
	\geq
	h\min\left\{
	\VOL(S),
	\VOL(V\setminus S)
	\right\}$.
	Since every vertex has degree at least $\alpha n$, $\VOL(S)
	=\sum_{u\in S}\deg(u)
	\geq\alpha ns$.
	Moreover, $n-s\geq s$, so $\VOL(V\setminus S)
	\geq\alpha n(n-s)
	\geq\alpha ns$.
	Thus both sides of the cut have volume at least
	$\alpha ns$, and consequently
	\begin{equation}
		|E(S,V\setminus S)|\geq h\alpha ns.
		\label{eq:host-crossing-edges}
	\end{equation}
	Since $G$ is simple, $\deg(u)\leq n$ for every $u\in V$ and
	\[
	\frac{1}{s}\sum_{u\in S}
	\frac{|N(u)\setminus S|}{\deg(u)}
	\geq
	\frac{1}{ns}\sum_{u\in S}|N(u)\setminus S|
	=
	\frac{|E(S,V\setminus S)|}{ns},
	\]
	where the equality holds because each edge crossing the
	cut is counted exactly once, at its endpoint in $S$.
	Applying~\eqref{eq:host-crossing-edges}, we obtain
	\[
	\frac{1}{s}\sum_{u\in S}
	\frac{|N(u)\setminus S|}{\deg(u)}
	\geq
	\frac{h\alpha ns}{ns}
	=h\alpha.
	\]
\end{proof}
\noindent
A request from $v$ chooses uniformly among its neighbors.
Therefore, its probability of reaching a fixed set
$C\subseteq V$ is
\[
\frac{|N(v)\cap C|}{\deg(v)}
\le \frac{|C|}{\deg(v)}
\le \frac{|C|}{\alpha n}.
\]
The degrees of different vertices may differ, but this
upper bound holds for every source vertex because every
vertex has at least $\alpha n$ neighbors.

\noindent
To see how we use this observation, consider a run of the $\RAES$ protocol at some time $t$, fix the past and choose
a set $R$ of (currently) pending slots before revealing the current
proposals. Then reveal where every pending slot outside
$R$ sends its current request. The destinations chosen
by the slots in $R$ are the only remaining randomness
in the current round, and these choices are independent.

\noindent
At each receiver $w$, we now know how many connection
requests it accepted in previous rounds and how many
current requests it receives from slots outside $R$.
Call $w$ \emph{heavy} if the sum of these two numbers is
at least $cd/2$.
The total number of requests accepted in previous rounds,
plus the number of current requests from slots outside $R$,
is at most $nd$. Since each heavy receiver contributes
at least $cd/2$ to this total, at most $2n/c$ receivers
can be heavy. The probability that any one request
from $R$ reaches this set is therefore at most
\[
\frac{2n/c}{\alpha n}=\frac{2}{\alpha c}.
\]

\noindent
At a receiver that is not heavy, the number of requests
accepted in previous rounds plus the number of current
requests arriving from outside $R$ is less than $cd/2$.
For a request from $R$ to be rejected at this receiver,
adding the current requests from $R$ must bring this
total above the capacity $cd$. Therefore, more than
$cd/2$ requests from $R$ must choose that same receiver.

\noindent
Consequently, if every request from $R$ is rejected,
each request either reaches a heavy receiver or belongs
to a group of more than $cd/2$ requests from $R$
arriving at the same non-heavy receiver.
Thus, the requests that reach non-heavy receivers must
be concentrated on a small number of destinations.

\noindent
The proof bounds these two possibilities together.
For any fixed set of $k$ other receivers, each request
has probability at most $k/(\alpha n)$ of reaching that
set. Independence of the unrevealed proposals lets us
multiply the bounds for a specified choice of slots
and receivers. We then sum over the possible choices.
This argument uses the lower bound on the host degrees,
without requiring those degrees to be equal.

\medskip\noindent
Fix a round $t$ and its complete past history
$I_{\mathrm{hist}}$.
Let $P$ be the set of currently pending slots, and choose
$R\subseteq P$, with $r=|R|$, before revealing any current
proposals. Reveal the current destinations of all slots
in $P\setminus R$.
Let $\Ii$ denote the information consisting of
$I_{\mathrm{hist}}$, the chosen set $R$, and these
revealed destinations.
\begin{lemma}\label{lemma:slot_capacity}
	Let $G$ be a simple graph on $n$ vertices satisfying
	$\delta(G)\geq\alpha n$, where $\alpha\in(0,1]$.
	Consider $\RAES(n,d,c)$ with integers $d\geq1$ and
	$c\geq2$, where each pending slot samples independently
	and uniformly from its source's neighborhood.
	Let $\Ee$ be the event that every request sent by a slot
	in $R$ is rejected in the current round.
	For every possible value of $\Ii$, we have
	\[
	\pr\left(\Ee\,\mid\,\Ii\right)
	\leq \left(\frac{13}{\alpha c}\right)^r.
	\]
\end{lemma}

\begin{proof}
	Imagine to pause the execution of the protocol, just before
	a round $t$. We expose the information $\Ii$ in this
	specific order:
	\begin{itemize}
		\item[(1)] Fix the entire history $I_\mathrm{hist}$,
		this includes the slots have been accepted, their
		destinations and which slots are still pending;
		\item[(2)] Choose a set $R$ of currently pending slots
		before revealing any current proposals, and set
		$I_{\mathrm{slots}}=R$;
		\item[(3)] Reveal the current destination of every
		pending slot outside $R$, let this be
		$I_\mathrm{dest}$.
	\end{itemize}
	
	After conditioning on $\Ii$, only the current
	destinations proposed by slots in $R$ remain random.
	Let $P$ be the set of all currently pending slots,
	so that $R\subseteq P$. For each receiver $w\in V$,
	let $b_w$ be the number of previously accepted requests
	into $w$, plus the number of current requests into $w$
	sent by slots in $P\setminus R$. The value of $b_w$ is
	fixed by $\Ii$. Now, there are $nd$ slots and
	\emph{exactly} $nd-|P|$ have been already accepted.
	Moreover, of the $|P|$ pending slots, $|P|-r$ lie outside
	$R$. Each sends one current request, whose destination
	we have fixed. Each of these contributions appears in
	exactly one $b_w$, so
	\[
	\sum_{w\in V}b_w
	=\sum_{w\in V}a_w+\sum_{w\in V}f_w
	=nd-|P|+|P|-r
	=nd-r
	\]
	where $a_w$ is the number of links that has been
	(previously) accepted into $w$ and $f_w$ is the current
	number of requests from outside the set $R$ targeting
	$w$. We now use the following identity to bound how many
	receivers can already have a large fixed amount of connection requests ,i.e., load. Notice
	that every receiver has a fixed incoming capacity of
	$cd$. To this end let
	\[
	\Bb=\left\{w\,:\,b_w\geq\frac{cd}{2}\right\}
	\]
	be the set of the \emph{heavy} receivers. The threshold
	$cd/2$ is convenient for our analysis, indeed outside
	this set the unrevealed requests in $R$ must contribute
	substantial additional load to trigger the rejection
	step of the protocol. Now we prove that $|\Bb|\leq2n/c$. By definition,
	every vertex in $\Bb$ contributes at least $cd/2$ to
	the total fixed load, this implies that
	\[
	|\Bb|\frac{cd}{2}\leq\sum_{w\in\Bb}b_w
	\]
	observe that all loads are non-negative, thus
	\[
	\sum_{w\in\Bb}b_w
	\leq\sum_{w\in V}b_w
	=nd-r
	\leq nd
	\]
	putting all together, we get $|\Bb|\leq2n/c$.
	The intuition behind this result is that when $c$ is
	large only a small fraction of receivers can be heavy.
	Now consider a receiver $w\notin\Bb$, by definition
	$b_w<cd/2$. Let $x_w$ be the number of requests from
	$R$ that chose $w$ in the current round. Its total load
	for the acceptance decision is $b_w+x_w$ (this includes
	its previously accepted load and \emph{all} current
	requests). Suppose $x_w\ge1$ and the requests reaching
	$w$ are rejected. By the acceptance rule of the protocol we have that
	$b_w+x_w>cd$. Since $w\notin\Bb$, we have $b_w<cd/2$,
	and hence
	\[
	x_w>cd-b_w>\frac{cd}{2}.
	\]
	Because $x_w$ is an integer, this implies
	\[
	x_w\ge L,
	\qquad
	L=\left\lfloor\frac{cd}{2}\right\rfloor+1.
	\]
	Consequently, if every request in $R$ is rejected
	every receiver $w\notin\Bb$ that is hit by $R$ must
	receive at least $L$ request from $R$. We can use this
	fact to bound the number of distinct receivers the
	requests can reach. Suppose that all requests in $R$
	are rejected. Let $\ell$ be the number of requests in
	$R$ whose destination lies outside $\Bb$. The other
	$r-\ell$ requests land in the heavy set. For $\ell>0$,
	let $k$ be the number of \emph{distinct} receivers
	outside $\Bb$ reached by those $\ell$ requests. We just
	proved that each of these $k$ receivers must get at
	least $L$ requests from $R$. Since there are only
	$\ell$ such requests altogether, we have
	\[
	\ell
	=\sum_{\substack{w\notin\Bb\\x_w>0}}x_w
	\geq kL
	\]
	This means that
	$1\leq k\leq\lfloor\ell/L\rfloor$.
	Now, this is the restriction we well use, indeed the
	requests landing outside $\Bb$ must concentrate on a
	small set of destinations.
	
	Recall that $R$ contains $r$ pending slots, and the
	heavy set $|\Bb|\leq2n/c$. Let us fix a subset
	$A\subseteq R$ of $\ell$ slots and a set
	$U\subseteq V\setminus\Bb$ of $k$ vertices. Consider
	the event that every slot in $A$ proposes a connection
	to a vertex in $U$ and that every slot in $R\setminus A$
	proposes a connection to a vertex in $\Bb$.
	
	Throughout the remainder of this proof, all
	probabilities are conditional on $\Ii$, even when
	this conditioning is not displayed explicitly.
	
	First, we bound each slot's probability. A slot
	originating at a vertex $v$ chooses u.a.r. among its
	$\deg_G(v)\geq\alpha n$ neighbors. Thus,
	\[
	\pr\left(v\text{'s proposal lands in }\Bb\right)
	=\frac{|N(v)\cap\Bb|}{\deg_G(v)}
	\leq\frac{|\Bb|}{\alpha n}
	\leq\frac{2}{\alpha c}.
	\]
	Likewise,
	\[
	\pr\left(v\text{'s proposal lands in }U\right)
	=\frac{|N(v)\cap U|}{\deg_G(v)}
	\leq\frac{k}{\alpha n}.
	\]
	Observe that these bounds hold for every origin $v$.
	Now, under our conditioning, the fresh proposals of
	the slots in $R$ are independent. There are $r-\ell$
	slots required to hit $\Bb$, and $\ell$ to hit $U$.
	Define the following event
	\[
	\Ee_{A,U}
	=\{\text{every slot in $A$ hits $U$,
		every slot in $R\setminus A$ hits $\Bb$}\}.
	\]
	If slot $i$ originates at $v_i$, under our conditioning
	we have:
	\[
	\begin{aligned}
		\pr\left(\Ee_{A,U}\,\mid\,\Ii\right)
		&=
		\prod_{i\in R\setminus A}
		\frac{|N(v_i)\cap\Bb|}{\deg_G(v_i)}
		\prod_{i\in A}
		\frac{|N(v_i)\cap U|}{\deg_G(v_i)}
		\\
		&\leq
		\left(\frac{2}{\alpha c}\right)^{r-\ell}
		\left(\frac{k}{\alpha n}\right)^\ell.
	\end{aligned}
	\]
	Now we apply the union bound, there are
	$\binom{r}{\ell}$ possible ways to pick the set $A$ of
	$\ell$ slots whose proposals land outside $\Bb$ and
	there are
	$\binom{n-|\Bb|}{k}\leq\binom{n}{k}$ ways to choose
	the set $U$ of $k$ receivers outside $\Bb$.
	For a fixed $\ell\in\{1,\ldots,r\}$, let
	$\Ee_{R,\Bb,\ell}$ be the event that every request
	from $R$ is rejected and exactly $\ell$ of these
	requests land outside $\Bb$.
	Then, we have
	\[
	\pr\left(\Ee_{R,\Bb,\ell}\right)
	\leq
	\binom{r}{\ell}
	\left(\frac{2}{\alpha c}\right)^{r-\ell}
	\sum_{k=1}^{\lfloor\ell/L\rfloor}
	\binom{n}{k}
	\left(\frac{k}{\alpha n}\right)^\ell
	\]
	If $\ell=0$, every request from $R$ lands in $\Bb$,
	an event of probability at most $(2/(\alpha c))^r$.
	Combining this bound with the bounds for
	$\ell=1,\ldots,r$, we obtain
	\[
	\begin{aligned}
		&\pr\left(
		\text{All request from $R$ are rejected}
		\right)
		\\
		&\qquad\leq
		\left(\frac{2}{\alpha c}\right)^r
		+
		\sum_{\ell=1}^r
		\binom{r}{\ell}
		\left(\frac{2}{\alpha c}\right)^{r-\ell}
		\sum_{k=1}^{\lfloor\ell/L\rfloor}
		\binom{n}{k}
		\left(\frac{k}{\alpha n}\right)^\ell.
	\end{aligned}
	\]
	Observe that for $0<\ell<L$ the inner sum is empty
	and contributes $0$. Thus, consider values of
	$\ell\geq L$, we can bound
	\[
	\binom{n}{k}
	\left(\frac{k}{\alpha n}\right)^\ell
	\leq
	\left(\frac{en}{k}\right)^k
	\left(\frac{k}{\alpha n}\right)^\ell
	=
	\alpha^{-\ell}e^k
	\left(\frac{k}{n}\right)^{\ell-k}.
	\]
	There are $nd$ slots altogether, so $\ell\leq nd$.
	Since $k\leq\ell/L$ we have
	\[
	\frac{k}{n}
	\leq\frac{\ell}{nL}
	\leq\frac{d}{L}
	\leq\frac{2}{c}
	\]
	where the last inequality follows from
	$L=\lfloor cd/2\rfloor+1>cd/2$.
	This means that
	\[
	\alpha^{-\ell}e^k
	\left(\frac{k}{n}\right)^{\ell-k}
	\leq
	\alpha^{-\ell}e^k
	\left(\frac{2}{c}\right)^{\ell-k}
	\leq
	\alpha^{-\ell}e^{\ell/L}
	\left(\frac{2}{c}\right)^{\ell(1-1/L)}.
	\]
	Where the last inequality follows from the fact that
	$k\leq\ell/L$. Since $0<2/c\le1$ and
	$\ell-k\ge\ell(1-1/L)$, we have
	\[
	\left(\frac{2}{c}\right)^{\ell-k}
	\le
	\left(\frac{2}{c}\right)^{\ell(1-1/L)}.
	\]
	Putting all together we get
	\[
	\binom{n}{k}
	\left(\frac{k}{\alpha n}\right)^\ell
	\leq
	\left[
	\frac{e^{1/L}}{\alpha}
	\left(\frac{2}{c}\right)^{1-1/L}
	\right]^\ell.
	\]
	Now we can use the above bound and the fact that $k$
	ranges from $1$ to $\lfloor\ell/L\rfloor$.
	This means that there are at most
	$\lfloor\ell/L\rfloor\leq\ell\leq2^\ell$ terms in
	the summation. Thus,
	\[
	\begin{aligned}
		\sum_{k=1}^{\lfloor\ell/L\rfloor}
		\binom{n}{k}
		\left(\frac{k}{\alpha n}\right)^\ell
		&\leq
		2^\ell
		\left[
		\frac{e^{1/L}}{\alpha}
		\left(\frac{2}{c}\right)^{1-1/L}
		\right]^\ell
		\\
		&=
		\left[
		\frac{2e^{1/L}}{\alpha}
		\left(\frac{2}{c}\right)^{1-1/L}
		\right]^\ell
	\end{aligned}
	\]
	To ease the proof, let $Y=\frac{2}{\alpha c}$ and
	$Z=\frac{2e^{1/L}}{\alpha}
	\left(\frac{2}{c}\right)^{1-1/L}$.
	Substituting these values into the union bound we get
	\[
	\begin{aligned}
		\pr\left(
		\text{All requests from $R$ are rejected}
		\right)
		&\leq
		Y^r+\sum_{\ell=1}^r
		\binom{r}{\ell}Y^{r-\ell}Z^\ell
		\\
		&=
		\sum_{\ell=0}^r
		\binom{r}{\ell}Y^{r-\ell}Z^\ell
		=
		(Y+Z)^r.
	\end{aligned}
	\]
	Now we can conclude the proof of the lemma.
	We need to bound $Y+Z$, to this end we rewrite $Z$ as
	\[
	Z
	=
	\frac{2e^{1/L}}{\alpha}
	\frac{2}{c}
	\left(\frac{c}{2}\right)^{1/L}
	=
	\frac{4}{\alpha c}
	\left(\frac{ec}{2}\right)^{1/L}.
	\]
	Therefore
	\[
	Y+Z
	=
	\frac{2+4(ec/2)^{1/L}}{\alpha c}.
	\]
	Next, we bound
	$L=\lfloor cd/2\rfloor+1>cd/2\geq c/2$
	because $d\geq1$. Using
	$1+\log(c/2)\leq c/2$ gives us
	\[
	\ln\left((ec/2)^{1/L}\right)
	=
	\frac{1+\ln(c/2)}{L}
	\leq\frac{c/2}{L}
	\leq1.
	\]
	Thus, $(ec/2)^{1/L}\leq e$.
	Finally we plug these upper bounds in our
	$Y+Z\leq(2+4e)/(\alpha c)\leq13/(\alpha c)$.
	Let $\Ee$ be the event encoding
	``All requests from $R$ are rejected'', then
	\[
	\pr\left(\Ee\,\mid\,\Ii\right)
	\leq
	\left(\frac{13}{\alpha c}\right)^r
	\]
\end{proof}

\subsection{Bounds for the accepted destinations}
To analyze expansion, we need to control the destinations of the
links that are eventually accepted. Each fresh connection request is sampled
uniformly from the neighbors of its source node, but acceptance depends
on the other connection requests and on the accumulated incoming loads of the nodes.
Consequently, the final destinations may be biased and dependent.

\medskip
\noindent The next lemma bounds the probability that a fixed collection
of slots all send requests to specific target sets. Each selected slot
represents an outgoing edge whose destination has not yet been
settled. We fix these slots and their target sets before the
execution, and ask whether every selected slot eventually
obtains an accepted connection to a vertex in its target set (i.e. available neighbors in the host graph).
Notice that the slots may belong to different vertices, and their requests
may be accepted in different rounds.

\noindent If each selected slot made just one fresh proposal, the
probability that all proposals land in their target sets
would be the product of their individual probabilities,
because fresh proposals are independent. However, this
does not directly describe the accepted connections.
A rejected request is followed by another attempt, and
whether a request is accepted depends on the other requests
reaching the same receiver. Therefore, we cannot assume
that the destinations of the accepted connections are
independent.

\medskip
\noindent Let $c\ge2$ and suppose that $q=13/(\alpha c)<1$.
The idea is to use Lemma~\ref{lemma:slot_capacity} to control
the effect of these repeated attempts. For a single pending
slot, the probability of getting another rejection is at most $q$
after every possible past history. Allowing zero, one, two,
or more rejections before acceptance leads to the geometric
factor
\[
1+q+q^2+\cdots=\frac{1}{1-q}.
\]
For several selected slots, we cannot directly multiply
the individual bounds, because their acceptance decisions
are dependent. Here we use the stronger guarantee of
Lemma~\ref{lemma:slot_capacity}: for any $r$ pending slots,
the probability that all their current requests are rejected
is at most $q^r$, even after fixing the past and the current
destinations of all other pending slots.
This allows us to obtain the same factor $1/(1-q)$
for each selected slot without assuming independence
of the accepted destinations.

Before the execution of RAES, fix a set $I\subseteq[nd]$ of
distinct labeled slots and a target set $B_i\subseteq V$
for each $i\in I$.
If slot $i$ originates at vertex $v_i$, define
\[
p_i=\frac{|N_G(v_i)\cap B_i|}{\deg_G(v_i)}.
\]
Thus, $p_i$ is the probability that one fresh proposal
from slot $i$ lands in $B_i$. The next lemma shows that
the probability that all selected slots are eventually
accepted in their target sets is at most
$\prod_{i\in I}p_i/(1-q)$.

\medskip
\noindent Later this lemma will help us because we will apply this bound by choosing the slots from
vertices in a set $S$ and taking $B_i=S$ for every selected
slot. In this case, the event in the lemma says that all
these outgoing edges remain inside $S$. Bounding the
probability of this event will allow us to show that
many outgoing edges must instead leave $S$.

\begin{lemma}
	\label{lem:endpoints}
	Let $G$ be a simple graph on $n$ vertices satisfying
	$\delta(G)\ge\alpha n$, where $\alpha\in(0,1]$.
	Let $d\ge1$ and $c\ge2$ be integers, and suppose
	that $q=13/(\alpha c)<1$.
	With $I$, $B_i$, and $p_i$ defined above, we have
	\[
	\pr\bigl(
	\text{every slot $i\in I$ is eventually
		accepted in $B_i$}
	\bigr)
	\le
	\prod_{i\in I}\frac{p_i}{1-q}.
	\]
\end{lemma}

\begin{proof}
	Let us start with one selected slot $i$ and define a quantity
	that keeps track of its progress toward being accepted in its
	$B_i$. Recall that $p_i$ is the probability that one fresh
	proposal lands in $B_i$. First, notice that if $p_i=0$ for any
	selected slot, then the event in the lemma is impossible, so
	the bound holds immediately. From now on, we assume $p_i>0$.
	Let us define $z_i=p_i/(1-q)$. After round $t$ of the algorithm,
	we give the slot the following weight score:
	\[
	W_i(t)=
	\begin{cases}
		z_i, & \text{if it is still pending},\\[2mm]
		1, & \text{if it has been accepted in }B_i,\\[2mm]
		0, & \text{if it has been accepted outside }B_i.
	\end{cases}
	\]
	The values $1$ and $0$ records success and failure, indeed
	observe that
	\begin{itemize}
		\item Once accepted inside $B_i$, the desired outcome
		for this slot is permanently achieved.
		\item Once accepted outside $B_i$, the desired outcome
		is permanently impossible.
		\item While pending, its outcome is unresolved, so we
		keep the weight $z_i$.
	\end{itemize}
	Initially it holds $W_i(0)=z_i$ for all $i$ and after
	acceptance, its weight remains at $0$ or $1$. The pending
	weight $z_i$ need not be a probability and may exceed $1$.
	Now, to keep track of the simultaneous success of the selected
	slots, we define the product
	\[
	M_t=\prod_{i\in I}W_i(t).
	\]
	It's easy to see that once all selected slots have been
	accepted, $M_t=1$ if every slot was accepted inside its target
	set, and $M_t=0$ otherwise. We study how $M_t$ changes during
	one round, keeping the entire past fixed. The trick is to show
	that $M_t$ is a nonnegative supermartingale. First, if
	$M_{t-1}=0$, some selected slot has already been accepted
	outside its target set. That cannot be undone, so $M_t=0$
	as well. Therefore, suppose that $M_{t-1}>0$.
	Let $A\subseteq I$ be the set of selected slots that are still
	pending at the beginning of round $t$. The other selected
	slots have already succeeded and keep weight $1$, so only
	slots in $A$ can change the product. For $i\in A$, let
	\[
	J_i=
	\begin{cases}
		1\quad\text{If the request is rejected},\\
		0\quad\text{Otherwise.}
	\end{cases}
	\]
	be the indicator that keeps track of rejection in the current
	round (thus $1-J_i$ is the indicator of acceptance).
	Moreover, let
	\[
	T_i=
	\begin{cases}
		1\quad\text{If slot $i$ proposes to a node in $B_i$},\\
		0\quad\text{Otherwise.}
	\end{cases}
	\]
	Observe that $(1-J_i)T_i$ equals $1$ exactly when the request
	is accepted inside $B_i$. Then to understand by what factor
	the weight changes during the current round define
	\[
	\frac{W_i(t)}{W_i(t-1)}
	=
	J_i+(1-J_i)\frac{T_i}{z_i}.
	\]
	Observe that rejection gives $1$; acceptance gives $T_i/z_i$,
	which is either $1/z_i$ or $0$. Suppose $M_{t-1}>0$.
	The selected slots that have already been accepted keep
	weight $1$, so only the pending slots in $A$ can change the
	product. Multiplying their individual weight ratios gives
	the overall multiplicative change in round $t$:
	\[
	\frac{M_t}{M_{t-1}}
	=
	\prod_{i\in A}
	\left(J_i+(1-J_i)\frac{T_i}{z_i}\right)
	\leq
	\prod_{i\in A}
	\left(J_i+\frac{T_i}{z_i}\right)
	\]
	where the last inequality follows from the fact that $J_i$
	is either $0$ or $1$ and $T_i/z_i\geq0$. This implies that
	$(1-J_i){T_i}/{z_i}\leq{T_i}/{z_i}$, thus
	$J_i+(1-J_i){T_i}{/z_i}\leq J_i+{T_i}/{z_i}$.
	Now, we expand the product. Let $R\subseteq A$ be the slots
	contributing to the rejection indicators and $A\setminus R$
	the slots $i$ contributing to $T_i/z_i$. We can expand the
	product as follows:
	\[
	\prod_{i\in A}\left(J_i+\frac{T_i}{z_i}\right)
	=
	\sum_{R\subseteq A}
	\left(\prod_{i\in R}J_i\right)
	\left(\prod_{i\in A\setminus R}\frac{T_i}{z_i}\right).
	\]
	Fix one subset $R\subseteq A$.
	Let $I_{\mathrm{hist}}$ denote the complete history
	before the current round.
	Reveal the current destinations of every pending
	slot outside $R$, and denote this information by
	$I_{\mathrm{dest}}$.
	Write $\Ii=(I_{\mathrm{hist}},R,I_{\mathrm{dest}})$.
	Under this conditioning, each $T_i$ with
	$i\in A\setminus R$ is fixed. Thus,
	$\prod_{i\in A\setminus R}T_i/z_i$ is a fixed,
	nonnegative number.
	
	Moreover, $\prod_{i\in R}J_i$ is the indicator
	that every request from $R$ is rejected.
	Lemma~\ref{lemma:slot_capacity} therefore gives
	\[
	\E\left[
	\prod_{i\in R}J_i
	\;\middle|\;\Ii
	\right]
	=
	\pr(\text{all $R$ rejected}\mid\Ii)
	\leq q^{|R|}.
	\]
	Combining these observations
	\[
	\E\left[
	\prod_{i\in R}J_i
	\prod_{i\in A\setminus R}\frac{T_i}{z_i}
	\;\middle|\;\Ii
	\right]
	\leq
	q^{|R|}
	\prod_{i\in A\setminus R}\frac{T_i}{z_i}.
	\]
	Now we average over $I_{\mathrm{dest}}$, keeping the past
	$I_{\mathrm{hist}}$ and the chosen set $R$ fixed.
	Our previous bound holds for every possible realization of
	those outside destinations. Averaging both sides therefore
	gives
	\begin{align*}
		&\E\left[
		\left(\prod_{i\in R}J_i\right)
		\left(\prod_{i\in A\setminus R}\frac{T_i}{z_i}\right)
		\;\middle|\;I_{\mathrm{hist}},R
		\right]\\
		&\qquad\leq
		q^{|R|}
		\E\left[
		\prod_{i\in A\setminus R}\frac{T_i}{z_i}
		\;\middle|\;I_{\mathrm{hist}},R
		\right].
	\end{align*}
	We can compute this remaining expectation:
	(1) each $T_i$ is $1$ when slot $i$'s fresh proposal lands
	in $B_i$, an event of probability $p_i$.
	Thus $\E[T_i\mid I_{\mathrm{hist}},R]=p_i$;
	(2) given the past, the fresh proposals of these slots are
	independent; and, (3) the numbers $z_i$ are fixed.
	Consequently,
	\[
	\E\left[
	\prod_{i\in A\setminus R}\frac{T_i}{z_i}
	\;\middle|\;I_{\mathrm{hist}},R
	\right]
	=
	\prod_{i\in A\setminus R}\frac{p_i}{z_i}.
	\]
	Substituting, we obtain
	\[
	\E\left[
	\left(\prod_{i\in R}J_i\right)
	\left(\prod_{i\in A\setminus R}\frac{T_i}{z_i}\right)
	\;\middle|\;I_{\mathrm{hist}},R
	\right]
	\leq
	q^{|R|}
	\prod_{i\in A\setminus R}\frac{p_i}{z_i}.
	\]
	
	Now we sum the bounds over all subsets $R\subseteq A$.
	\begin{align*}
		\E\left[
		\frac{M_t}{M_{t-1}}
		\;\middle|\;I_{\mathrm{hist}}
		\right]
		&\leq
		\sum_{R\subseteq A}
		q^{|R|}
		\prod_{i\in A\setminus R}\frac{p_i}{z_i}\\
		&=
		\sum_{R\subseteq A}
		q^{|R|}(1-q)^{|A|-|R|}\\
		&=
		\sum_{r=0}^{|A|}
		\binom{|A|}{r}q^r(1-q)^{|A|-r}\\
		&=(q+(1-q))^{|A|}\\
		&=1.
	\end{align*}
	Where the first equality follows from the fact that
	$z_i={p_i}/(1-q)$.
	
	Since $M_{t-1}>0$ is already determined by the fixed past,
	multiplying by it gives
	\[
	\E[M_t\mid I_{\mathrm{hist}}]\leq M_{t-1}.
	\]
	The same conclusion holds when $M_{t-1}=0$, because then
	$M_t=0$. Moreover, for every $t$,
	\[
	0\le M_t\le\prod_{i\in I}\max\{1,z_i\}<\infty.
	\]
	Thus, $M_t$ is integrable. Together with the conditional
	expectation inequality above, this shows that
	$\{M_t\}_{t\ge0}$ is a nonnegative supermartingale with
	respect to the execution history. We now proceed with the
	last step to conclude the proof. For any fixed $T$, let
	$\Ee_T$ be the event that all selected slots have been
	accepted in their prescribed target sets by round $T$.
	Since $\ONE_{\Ee_T}\le M_T$, the above bound gives
	\[
	\pr(\Ee_T)
	\leq\E[M_T]
	\leq M_0
	=\prod_{i\in I}\frac{p_i}{1-q}.
	\]
	The events $\Ee_T$ increase with $T$.
	Since $I$ is finite, their union is exactly the event
	that every selected slot is eventually accepted
	in its prescribed target set.
	Therefore,
	\[
	\pr\bigl(
	\text{every slot $i\in I$ is eventually
		accepted in $B_i$}
	\bigr)
	=
	\lim_{T\to\infty}\pr(\Ee_T)
	\le
	\prod_{i\in I}\frac{p_i}{1-q}.
	\]
\end{proof}

\subsection{Expansion analysis}
Now we continue with the expansion argument.
Let $a(S)$ be the number of slots originating in $S$
that are eventually accepted outside $S$.
\begin{lemma}[Expansion on irregular hosts]
	\label{lem:irregular-outgoing-expansion}
	Let $G$ be a simple graph on $n\geq 4$ vertices satisfying $\delta(G)\geq\alpha n$, $\Phi(G)\geq h$, where $\alpha,h\in(0,1]$.
	Let $\kappa=h\alpha$, and let $c,d$ be positive integers
	such that
	\[
	c\geq\frac{65}{\alpha\kappa},
	\qquad
	d\ge\frac{264}{\kappa}
	\ln\left(\frac{64}{\alpha^2}\right).
	\]
	Then, with probability at least $1-n^{-13}$,
	simultaneously for every $S\subseteq V$ with
	$1\le |S|\le n/2$, we have
	\[
	a(S)>\frac{\kappa d|S|}{4}.
	\]
\end{lemma}
\begin{proof}
	Set $\kappa=h\alpha$ and $q=13/(\alpha c)\leq\kappa/5<1$.
	We will show that, with probability at least $1-n^{-13}$,
	every set $S\subseteq V$ with $1\leq |S|\leq n/2$
	satisfies
	\[
	a(S)>\frac{\kappa d|S|}{4},
	\]
	where $a(S)$ counts accepted outgoing links from $S$
	to $V\setminus S$, including multiplicities. First, let us fix such a set $S$ and write $s=|S|$. The vertices in $S$ own exactly $ds$ slots, which we index by $[ds]$.
	Let $X$ be the number of these slots eventually accepted inside $S$.
	
	The single-slot consequence of Lemma~\ref{lemma:slot_capacity}, iterated over rounds and followed by a union bound over all $nd$
	slots, gives
	\[
	\pr(T>t)\leq ndq^t,
	\]
	where $T$ is the completion round. Observe that since $q<1$, the process terminates almost surely. Thus, every slot originating in $S$ is eventually accepted either inside or outside $S$, and hence $X+a(S)=ds$ almost surely. Let
	\[
	k=\left\lceil
	\left(1-\frac{\kappa}{4}\right)ds
	\right\rceil.
	\]
	Using $a(S)=ds-X$ and the fact that $X$ is integer-valued,
	we obtain
	\begin{equation}
		\pr\left(a(S)\leq\frac{\kappa ds}{4}\right)
		=
		\pr\left(X\geq
		\left(1-\frac{\kappa}{4}\right)ds\right)
		=
		\pr(X\geq k).
		\label{eq:irregular-cut-failure}
	\end{equation}
	For each slot $i\in[ds]$, let $v_i$ be its source and let
	\[
	p_i=\frac{|N(v_i)\cap S|}{\deg(v_i)},
	\qquad\text{and}\qquad
	r_i=\frac{p_i}{1-q}.
	\]
	Applying Lemma~\ref{lem:endpoints} with target
	set $S$ for every selected slot gives, for every fixed
	$J\subseteq[ds]$,
	\begin{equation}
		\pr\left(
		\text{every slot in $J$ is eventually accepted in $S$}
		\right)
		\leq \prod_{i\in J}r_i.
		\label{eq:irregular-subset-bound}
	\end{equation}
	Now, let 
	\[
	\Op_S
	=\frac{1}{s}\sum_{u\in S}
	\frac{|N(u)\cap S|}{\deg(u)},
	\qquad\text{and}\qquad
	\mu=\frac{1}{ds}\sum_{i=1}^{ds}r_i.
	\]
	Since every vertex in $S$ owns exactly $d$ slots, $\mu={\Op_S}/{(1-q)}$ The minimum-degree assumption of $G$ gives $\Op_S\leq{s}/{(\alpha n)}$. Moreover, Lemma~\ref{lem:average-escape} implies
	\[
	\Op_S
	=
	1-\frac{1}{s}\sum_{u\in S}
	\frac{|N(u)\setminus S|}{\deg(u)}
	\le1-\kappa.
	\]
	Consequently,
	\[
	\mu\leq
	\min\left\{
	\frac{s}{\alpha n (1-q)},
	\frac{1-\kappa}{1-q}
	\right\}.
	\]
	Since $q\leq\kappa/5\leq 1/5$, we have ${1}/{(1-q)}\le{5}/{4}\leq 2$. Furthermore,
	\[
	\frac{1-\kappa}{1-q}
	=
	1-\frac{\kappa-q}{1-q}
	\leq
	1-(\kappa-q)
	\leq
	1-\frac{4\kappa}{5}
	\leq
	1-\frac{\kappa}{2}.
	\]
	Thus we get
	\begin{equation}
		\mu\leq
		\min\left\{
		\frac{2s}{\alpha n},
		1-\frac{\kappa}{2}
		\right\}.
		\label{eq:irregular-mean-bound}
	\end{equation}
	For each $i\in[ds]$, let $Z_i$ be the indicator that
	slot $i$ is eventually accepted inside $S$. Then $X=\sum_{i=1}^{ds}Z_i$. We recall that $X$ is the number of slots eventually accepted inside $S$ and that
	we want to bound the probability that many slots are accepted
	inside $S$. We use the exponential-moment approach for dependent indicators of Panconesi and Srinivasan~\cite{PanconesiSrinivasan1997}. For $z>1$, if $X\geq k$, then $z^X\geq z^k$,
	so Markov's inequality gives
	\[
	\pr(X\geq k)\leq\frac{\E[z^X]}{z^k}.
	\]
	Thus it suffices to upper bound $\E[z^X]$.
	We do this by expanding the product below. After taking
	expectations, each term involves the probability that all slots
	in a specified set $J$ are accepted inside $S$.
	Lemma~\ref{lem:endpoints} bounds each of these
	probabilities, allowing us to bound the entire sum. So what we get is that for every $z\geq 1$, expanding the product gives
	\begin{align*}
		z^X &= z^{\left(\sum_{i = 1}^{ds} Z_i\right)}\\
		&=
		\prod_{i=1}^{ds}\bigl(1+(z-1)Z_i\bigr)&( \text{from }z^{Z_i}=1+(z-1)Z_i)\\
		&=
		\sum_{J\subseteq[ds]}
		\left(\prod_{i\in J}(z-1)Z_i\right)
		\left(\prod_{i\in[ds]\setminus J}1\right)\\
		&=
		\sum_{J\subseteq[ds]}
		(z-1)^{|J|}\prod_{i\in J}Z_i.
	\end{align*}
	Observe that all coefficients are nonnegative, so taking expectations
	and applying~\eqref{eq:irregular-subset-bound} gives
	\begin{align}
		\E[z^X]
		&=
		\sum_{J\subseteq[ds]}
		(z-1)^{|J|}
		\E\left[\prod_{i\in J}Z_i\right]\nonumber\\
		&\le
		\sum_{J\subseteq[ds]}
		(z-1)^{|J|}\prod_{i\in J}r_i\nonumber\\
		&=
		\prod_{i=1}^{ds}\bigl(1+(z-1)r_i\bigr)\nonumber\\
		&\leq \left(
		\frac{1}{ds}\sum_{i=1}^{ds}
		\bigl(1+(z-1)r_i\bigr)
		\right)^{ds}&(\text{arithmetic-geometric mean inequality)}\nonumber\\
		& = 
		\left(
		1+(z-1)\frac{1}{ds}\sum_{i=1}^{ds}r_i
		\right)^{ds} & (\text{definition of }\mu)\nonumber\\
		&=\left(1+(z-1)\mu\right)^{ds}\label{eq:irregular-generating-function}.
	\end{align}
	Taking $z=2$ in \eqref{eq:irregular-generating-function}
	and using $a(S)=ds-X$, we obtain
	\begin{align*}
		\E[2^{-a(S)}]
		&=2^{-ds}\E[2^X]\\
		&\le
		\left(\frac{1+\mu}{2}\right)^{ds}\\
		&\le
		\left(1-\frac{\kappa}{4}\right)^{ds}\\
		&\le
		\exp\left(-\frac{\kappa ds}{4}\right).
	\end{align*}
	The second inequality uses
	$\mu\le1-\kappa/2$ from
	\eqref{eq:irregular-mean-bound}.
	The last inequality follows from
	$1-\kappa/4\le e^{-\kappa/4}$.
	Now we apply Markov's inequality to $2^{-a(S)}$
	\begin{align*}
		\pr\left(a(S)\leq\frac{\kappa ds}{4}\right)
		&=
		\pr\left(
		2^{-a(S)}\geq 2^{-\kappa ds/4}
		\right)\\
		&\leq
		2^{\kappa ds/4}\E[2^{-a(S)}]\\
		&\leq
		\exp\left(
		-\frac{(1-\ln 2)\kappa ds}{4}
		\right).
	\end{align*}
	Since $\ln 2\le3/4$, we conclude that
	\begin{equation}
		\pr\left(a(S)\le\frac{\kappa ds}{4}\right)
		\leq
		\exp\left(-\frac{\kappa ds}{16}\right).
		\label{eq:irregular-exponential-tail}
	\end{equation}
	We next obtain a stronger bound when we have ${s}/{n}\leq{\alpha^2}/{64}$.
	In this range, $\sqrt{s/n}\le\alpha/8$, so
	\eqref{eq:irregular-mean-bound} gives
	\[
	\mu\le\frac{2s}{\alpha n}
	=\frac{2\sqrt{s/n}}{\alpha}\sqrt{s/n}
	\le\frac{\sqrt{s/n}}{4}.
	\]
	Recall that $k=\lceil(1-\kappa/4)ds\rceil$.
	If $X\geq k$, some collection of $k$ slots is completely
	accepted inside $S$. A union bound over these collections, followed by
	\eqref{eq:irregular-subset-bound}, gives
	\[
	\pr(X\ge k)
	\leq
	\sum_{\substack{J\subseteq[ds]\\|J|=k}}
	\prod_{i\in J}r_i.
	\]
	Applying Maclaurin's inequality~\cite{HLP1952} to $r_1,\ldots,r_{ds}$, we obtain
	\[
	\sum_{\substack{J\subseteq[ds]\\|J|=k}}
	\prod_{i\in J}r_i
	\le
	\binom{ds}{k}
	\left(\frac{1}{ds}\sum_{i=1}^{ds}r_i\right)^k
	=
	\binom{ds}{k}\mu^k.
	\]
	Since $\kappa\le1$, we have $k\ge3ds/4$.
	Using $\binom{ds}{k}\le2^{ds}$ and $\sqrt{s/n}/4\le1$,
	we conclude that
	\begin{align*}
		\pr\left(a(S)\le\frac{\kappa ds}{4}\right)
		&=
		\pr(X\ge k)\\
		&\le
		\binom{ds}{k}\mu^k\\
		&\le
		2^{ds}\left(\frac{\sqrt{s/n}}{4}\right)^{3ds/4}\\
		&=
		2^{-ds/2}\left(\frac{s}{n}\right)^{3ds/8}\\
		&\le \left(\frac{s}{n}\right)^{3ds/8}.
	\end{align*}
	Thus, when $\left({s}/{n}\right)\leq{\alpha^2}/{64}$ it holds
	\begin{equation}
		\pr\left(a(S)\le\frac{\kappa ds}{4}\right)
		\le \left(\frac{s}{n}\right)^{3ds/8}
		\label{eq:irregular-small-cut}
	\end{equation}
	To combine the two bounds, define $L=\ln\left({64}/{\alpha^2}\right)$, and $\eta={\kappa}/{(16L)}$.
	Then $e^{-L}=\alpha^2/64$.
	Since $\alpha\le1$ and $\kappa\le1$, we also have
	$0<\eta\le3/8$. If $s/n\le e^{-L}$, the small-set bound \eqref{eq:irregular-small-cut} gives
	\[
	\pr\left(a(S)\le\frac{\kappa ds}{4}\right)
	\le \left(\frac{s}{n}\right)^{3ds/8}
	\le \left(\frac{s}{n}\right)^{\eta ds},
	\]
	where the last inequality follows from $0<s/n<1$
	and $\eta\le3/8$. If $s/n>e^{-L}$, the bound
	\eqref{eq:irregular-exponential-tail} gives
	\[
	\pr\left(a(S)\le\frac{\kappa ds}{4}\right)
	\leq
	e^{-\kappa ds/16}
	=
	e^{-\eta Lds}
	\le \left(\frac{s}{n}\right)^{\eta ds}.
	\]
	Consequently, for every fixed $S\subseteq V$
	with $1\leq |S|\le n/2$ and $s=|S|$,
	\[
	\pr\left(a(S)\le\frac{\kappa ds}{4}\right)
	\le
	\left(\frac{s}{n}\right)^{\eta ds}.
	\]
	Our assumption $d\ge264L/\kappa$ ensures that $\eta d={\kappa d}/{(16L)}\geq 33/2$. Since $s/n<1$, we obtain
	\begin{equation}
		\pr\left(a(S)\le\frac{\kappa ds}{4}\right)
		\le
		\left(\frac{s}{n}\right)^{33s/2}.
		\label{eq:irregular-fixed-cut}
	\end{equation}
	Now, we are ready to conclude the proof. Let $\Ee$ be the event that some $S\subseteq V$ with $1\leq |S|\le n/2$ satisfies
	$a(S)\le\kappa d|S|/4$.
	By a union bound and~\eqref{eq:irregular-fixed-cut},
	\[
	\pr(\Ee)
	\le
	\sum_{s=1}^{\lfloor n/2\rfloor}
	\binom{n}{s}
	\left(\frac{s}{n}\right)^{33s/2}.
	\]
	For $s\le n/2$, we have $n/s\ge2$, and therefore
	$e\le(n/s)^{3/2}$.
	Using the standard binomial bound,
	\[
	\binom{n}{s}
	\le
	\left(\frac{en}{s}\right)^s
	\le
	\left(\frac{n}{s}\right)^{5s/2}.
	\]
	Consequently,
	\[
	\pr(\Ee)
	\le
	\sum_{s=1}^{\lfloor n/2\rfloor}
	\left(\frac{s}{n}\right)^{14s}.
	\]
	To bound this sum, we observe that $s/n\le1/2$ and
	$s\le2^{s-1}$ for every integer $s\ge1$.
	Hence
	\[
	\left(\frac{s}{n}\right)^s
	=
	\frac{s}{n}
	\left(\frac{s}{n}\right)^{s-1}
	\le
	\frac{1}{n}\frac{s}{2^{s-1}}
	\le
	\frac{1}{n}.
	\]
	Raising to the fourteenth power gives
	\[
	\left(\frac{s}{n}\right)^{14s}
	\le n^{-14}.
	\]
	It follows that
	\[
	\pr(\Ee)
	\le
	\lfloor n/2\rfloor\,n^{-14}
	\le n^{-13}.
	\]
	Thus, with probability at least $1-n^{-13}$,
	simultaneously for every set $S\subseteq V$
	with $1\leq |S|\le n/2$,
	\[
	a(S)>\frac{\kappa d|S|}{4},
	\]
\end{proof}

Now we convert this result to a result on the expansion of the multigraph obtained after forgetting the arcs orientation.
\begin{lemma}
	\label{lem:irregular-undirected-expansion}
	Under the assumptions of
	Lemma~\ref{lem:irregular-outgoing-expansion},
	let $H$ be the undirected multigraph obtained upon
	termination of RAES by forgetting edge orientations
	and keeping all edge multiplicities.
	Set $\kappa=h\alpha$. With probability at least $1-n^{-13}$, simultaneously for every $S\subseteq V$ with $1\leq |S|\le n/2$,
	\[
	\frac{|E_H(S,V\setminus S)|}
	{\VOL_H(S)}
	\ge
	\frac{\kappa}{8-\kappa}.
	\]
	In particular, on this event,
	\[
	\Phi(H)\ge\frac{\kappa}{8-\kappa}.
	\]
\end{lemma}
\begin{proof}
	By Lemma~\ref{lem:irregular-outgoing-expansion}, with
	probability at least $1-n^{-13}$, every nonempty
	$S\subseteq V$ with $|S|\le n/2$ satisfies
	\[
	a(S)>\frac{\kappa d|S|}{4}.
	\]
	Work on this event and fix such a set $S$.
	Write $s=|S|$, $a=a(S)$, and let $b$ be the number
	of accepted links originating in $V\setminus S$
	and ending in $S$. After forgetting orientations and retaining
	multiplicities, the number of crossing edges is $|E_H(S,V\setminus S)|=a+b$. The vertices in $S$ originate exactly $ds$ accepted
	links, of which $ds-a$ have both endpoints in $S$.
	Each internal edge contributes two to the volume,
	while each crossing edge contributes one, thus we have $\VOL_H(S)
	=2(ds-a)+(a+b)
	=2ds-a+b$.
	Since $b\ge0$ and $a\le ds$,
	\[
	\frac{|E_H(S,V\setminus S)|}
	{\VOL_H(S)}
	=
	\frac{a+b}{2ds-a+b}
	\ge
	\frac{a}{2ds-a}.
	\]
	Using $a>\kappa ds/4$, we obtain
	\[
	\frac{a}{2ds-a}
	\ge
	\frac{\kappa ds/4}{2ds-\kappa ds/4}
	=
	\frac{\kappa}{8-\kappa}.
	\]
	This proves the claimed bound simultaneously for
	all nonempty sets of size at most $n/2$. Finally, consider any nontrivial cut and let $T$
	be a side containing at most $n/2$ vertices.
	Then
	\[
	\frac{|E_H(T,V\setminus T)|}
	{\min\{
		\VOL_H(T),
		\VOL_H(V\setminus T)
		\}}
	\ge
	\frac{|E_H(T,V\setminus T)|}
	{\VOL_H(T)}
	\ge
	\frac{\kappa}{8-\kappa}.
	\]
	Taking the minimum over all nontrivial cuts gives
	$\Phi(H)\ge\kappa/(8-\kappa)$.
\end{proof}
At termination, every vertex originates exactly $d$
accepted links and receives at most $cd$, so
$d\le\deg_H(v)\le(c+1)d$ for every $v\in V$.
Together with Lemma~\ref{lem:irregular-undirected-expansion},
this proves Theorem~\ref{thm:irregular-multigraph-expansion}.
We conclude this section with the analysis of the running time and workload of the $\RAES$ protocol on irregular hosts.
The following lemma extends the running-time analysis of
Becchetti et al.~\cite[Lemmas~3.1--3.2]{Becchetti_soda_2020} to dense
irregular hosts. Furthermore, the minimum-degree assumption gives
the same bound on the rejection probability of an individual request. The subsequent bounded-differences argument requires independent proposals, but not identical sampling distributions.

\begin{lemma}
	\label{lem:irregular-runtime-work}
	Let $G$ be a simple graph on $n\ge4$ vertices with
	$\delta(G)\ge\alpha n$, where $\alpha\in(0,1]$ is fixed. Fix positive integers $c,d$, independent of $n$, with $c>2/\alpha$.
	Let $T$ be the completion round and $W$ the total number of requests. Set $N=nd$ and $q_0=1/(\alpha c)$.
	The process terminates almost surely, and
	\[
	\pr(T>t)\le nd  (1/(\alpha c))^t,
	\qquad\forall t\ge0,
	\]
	\[
	\E[W]\le\frac{nd}{1-1/(\alpha c)}.
	\]
	Moreover, with high probability, the protocol completes
	in $\Oo(\log n)$ rounds and sends $\Oo(n)$ connection requests.
\end{lemma}
It is straightforward to see that the $\RAES$ protocol can be implemented in all the major synchronous distributed computing models.

	\begin{corollary}\label{cor:dense-hosts}
		Let $\alpha,h\in(0,1]$ be constants, and let $G$ be a simple graph
		on $n\ge4$ vertices satisfying $\delta(G)\ge\alpha n$ and
		$\Phi(G)\ge h$. Fix positive integers $c,d$, independent of $n$,
		such that
		\[
		c\ge\frac{65}{h\alpha^2},
		\qquad
		d\ge\frac{264}{h\alpha}
		\ln\left(\frac{64}{\alpha^2}\right).
		\]
		With probability $1-\Oo(n^{-3})$, uniform $\RAES(n,d,c)$ on $G$
		terminates within $\Oo(\log n)$ rounds, makes $\Oo(n)$ requests
		in total, and produces an undirected spanning multigraph $H$
		satisfying
		\[
		\Phi(H)\ge\frac{h\alpha}{8-h\alpha},
		\qquad
		d\le\deg_H(v)\le(c+1)d
		\quad\text{for every }v\in V.
		\]
	\end{corollary}
Notice that  the constants hidden in the asymptotic notation may depend
on $\alpha,h,c,d$, but not on $n$.
\begin{proof}
	By Theorem~\ref{thm:irregular-multigraph-expansion}, the stated
	conductance and degree bounds hold with probability at least
	$1-n^{-13}$. Lemma~\ref{lem:irregular-runtime-work} gives the
	round and request bounds with probability $1-\Oo(n^{-3})$.
	A union bound proves the simultaneous guarantee.
\end{proof}

 \section{Robustness to adaptive near-uniform neighbor sampling}
 \label{sec:near-uniform}
 
 We now allow the sampling distributions to change during the
 execution. For example, after seeing which receivers rejected requests
 in one round, an adversary may change the distributions used by those
 requests in the next round. The adversary may also assign different
 distributions to two pending slots at the same vertex.
 
 Let $\Ff_{t-1}$ denote the history available before the proposals of
 round $t$ are drawn. For each pending slot $i$, with source $v_i$, the
 adversary chooses a probability distribution
 $\Dd_i^{(t)}$ on $N_G(v_i)$. Conditional on $\Ff_{t-1}$, the
 destinations of all pending slots are drawn independently from their
 respective distributions. The history includes all earlier proposals
 and acceptance decisions. A randomized adversary can also be considered:
 its private random seed may be included in the initial history,
 independently of the randomness used to draw the proposals.
 
We assume that there is a constant
 $\rho=1+\varepsilon\ge1$ such that, almost surely, for every round
 $t$, every pending slot $i$, and every $v\in N_G(v_i)$,
 \begin{equation}
 	\Dd_i^{(t)}(v)\le\frac{\rho}{\deg_G(v_i)}.
 	\label{eq:near-uniform-envelope}
 \end{equation}
 When $\varepsilon=0$, this condition forces each proposal to be
 uniform on the source's neighborhood. Taking
 $\Dd_i^{(t)}=\Dd_{v_i}$ in every round gives a model in which the sampler is fixed and does not change over time.

	\begin{theorem}\label{thm:near-uniform}
		Let $G$ be a simple graph on $n\ge4$ vertices with
		$\delta(G)\ge\alpha n$ and $\Phi(G)\ge h$, where
		$\alpha,h\in(0,1]$ are fixed. Put $\kappa=\alpha h$, and fix
		positive integers $c,d$, independent of $n$, satisfying
		\[
		c\ge\frac{65}{\alpha\kappa},
		\qquad
		d\ge\frac{264}{\kappa}\ln\left(\frac{64}{\alpha^2}\right).
		\]
		Suppose the adaptive sampling rule satisfies
		\eqref{eq:near-uniform-envelope} with $0\le\varepsilon\le h/4$,
		and that the requests in each round sample independently
		conditional on the history and the chosen distributions. Then, with probability $1-\Oo(n^{-3})$, $\RAES$ completes within
		$\Oo(\log n)$ rounds, makes $\Oo(n)$ requests in total, and
		produces an undirected spanning multigraph $H$ satisfying
		\[
		\Phi(H)\ge\frac{\kappa}{8-\kappa},
		\qquad
		d\le\deg_H(v)\le(c+1)d
		\quad\text{for every }v\in V.
		\]
	\end{theorem}

 \paragraph{Controlling the destination of a slot.}
 Under fixed sampling, the probability that a slot proposes into a
 given set is the same on every attempt. Under adaptive sampling,
 that probability can change after each rejection. To follow the slot
 across rounds, we use a deterministic upper bound that holds after
 every history. For a source $u$ and a target set $B\subseteq V$, we define
 \[
 p_u(B)=
 \min\left\{1,\frac{\rho\,|N_G(u)\cap B|}{d_u}\right\}.
 \]
 By~\eqref{eq:near-uniform-envelope}, every pending slot at $u$
 proposes into $B$ with conditional probability at most $p_u(B)$.
 
 \begin{lemma}
 	\label{lem:near-uniform-endpoints}
 	Suppose $\delta(G)\ge\alpha n$, the sampling rule satisfies
 	\eqref{eq:near-uniform-envelope}, and
 	\[
 	q_\rho=\frac{13\rho}{\alpha c}<1,
 	\qquad c\ge2.
 	\]
 	Fix a round $t$ and choose a set $R$ of pending slots using only
 	$\Ff_{t-1}$. Let $\Ii$ consist of $\Ff_{t-1}$ and the destinations
 	of all current proposals outside $R$. Then, almost surely,
 	\begin{equation}
 		\pr\bigl(\text{every slot in $R$ is rejected in round $t$}
 		\mid\Ii\bigr)
 		\le q_\rho^{|R|}.
 		\label{eq:near-uniform-rejection}
 	\end{equation}
 	
 	Moreover, fix before execution a collection $I$ of distinct slots and
 	a target set $B_i\subseteq V$ for each $i\in I$. Suppose $p_i$ is a
 	deterministic upper bound on $\Dd_i^{(t)}(B_i)$ whenever $i$ is
 	pending. Then
 	\begin{equation}
 		\pr\bigl(\text{every $i\in I$ is eventually accepted in $B_i$}\bigr)
 		\le \prod_{i\in I}\frac{p_i}{1-q_\rho}.
 		\label{eq:near-uniform-endpoints}
 	\end{equation}
 	In particular, one may take $p_i=p_{v_i}(B_i)$.
 \end{lemma}
 
 \begin{proof}
 	For the rejection bound, condition on $\Ii$ and write $r=|R|$.
 	The history fixes the sampling laws. By conditional independence,
 	revealing the proposals outside $R$ leaves the slots in $R$
 	independent with their prescribed laws. Thus, for any assignment
 	$(w_i)_{i\in R}$ of their destinations,
 	\[
 	\prod_{i\in R}\Dd_i^{(t)}(w_i)
 	\le \rho^r\prod_{i\in R}\frac{1}{\deg_G(v_i)}.
 	\]
 	Once $\Ii$ is fixed, the acceptance rule determines which
 	assignments cause every slot in $R$ to be rejected. Summing over
 	these assignments bounds the adaptive rejection probability by
 	$\rho^r$ times the corresponding probability under independent
 	uniform draws for the slots in $R$. Lemma~\ref{lemma:slot_capacity}
 	bounds the latter probability by $(13/(\alpha c))^r$. This proves
 	\eqref{eq:near-uniform-rejection}.
 	
 	For the endpoint bound, if $p_i=0$ for some $i\in I$, that slot
 	has probability zero of ever proposing into $B_i$, and the claim
 	follows. Otherwise put
 	\[
 	z_i=\frac{p_i}{1-q_\rho}.
 	\]
 	Following Lemma~\ref{lem:endpoints}, give slot $i$ weight $z_i$
 	while it is pending, weight $1$ after acceptance in $B_i$, and
 	weight $0$ after acceptance outside $B_i$. Let $W_i(t)$ be its
 	weight after round $t$, and put $M_t=\prod_{i\in I}W_i(t)$.
 	
 	We show that $(M_t)_{t\ge0}$ is a supermartingale. Fix the history
 	before round $t$. If $M_{t-1}=0$, then $M_t=0$ as well. Otherwise,
 	let $A\subseteq I$ be the slots still pending. For $i\in A$, let
 	$J_i$ indicate that its current proposal is rejected, and let $T_i$
 	indicate that the proposal lands in $B_i$. Then
 	\[
 	\frac{W_i(t)}{W_i(t-1)}
 	\le J_i+\frac{T_i}{z_i}.
 	\]
 	Indeed, a rejection preserves the pending weight, while acceptance
 	in $B_i$ changes the weight from $z_i$ to $1$.
 	
 	Expand the product of these upper bounds. In the term indexed by
 	$R\subseteq A$, take the rejection factor for each $i\in R$ and
 	the target factor for each $i\in A\setminus R$. Revealing the
 	proposals outside $R$ fixes all the target factors in this term.
 	By~\eqref{eq:near-uniform-rejection}, the conditional expectation
 	of the product of the rejection indicators is at most $q_\rho^{|R|}$.
 	Averaging over the revealed proposals and using their independence
 	conditional on $\Ff_{t-1}$ gives
 	\begin{align*}
 		\E\left[\frac{M_t}{M_{t-1}}\,\middle|\,\Ff_{t-1}\right]
 		&\le
 		\sum_{R\subseteq A}q_\rho^{|R|}
 		\prod_{i\in A\setminus R}
 		\frac{\Dd_i^{(t)}(B_i)}{z_i}\\
 		&\le
 		\prod_{i\in A}\left(q_\rho+\frac{p_i}{z_i}\right)
 		=1.
 	\end{align*}
 	This is the step that permits adaptation: the current law may
 	depend on all previous rounds, while the same $p_i$ bounds its
 	target probability after every history.
 	
 	It follows that $\E[M_t]\le M_0=\prod_{i\in I}z_i$ for every $t$.
 	If all selected slots have been accepted in their targets by round
 	$t$, then $M_t=1$. Since $M_t$ is nonnegative, the probability of
 	this event is at most $\E[M_t]$. Letting $t$ tend to infinity proves
 	\eqref{eq:near-uniform-endpoints}.
 \end{proof}
 
 \paragraph{How much escape probability survives the bias?}
 Fix a nontrivial cut and let $S$ be a side of smaller \emph{host
 	volume}, so that $\VOL_G(S)\le\VOL_G(V\setminus S)$. Conductance
 then gives
 \[
 |E_G(S,V\setminus S)|\ge h\VOL_G(S).
 \]
 We use this choice of side because conductance controls a
 degree-weighted average. In particular, summing the deterministic
 bounds $p_u(S)$ with weights $d_u$ gives
 \begin{align*}
 	\sum_{u\in S}d_u(1-p_u(S))
 	&\ge \VOL_G(S)-\rho\sum_{u\in S}|N_G(u)\cap S|\\
 	&=\VOL_G(S)
 	-\rho\bigl(\VOL_G(S)-|E_G(S,V\setminus S)|\bigr)\\
 	&\ge [1-\rho(1-h)]\VOL_G(S).
 \end{align*}
 Each $1-p_u(S)$ is nonnegative. Hence, whenever $\rho(1-h)<1$,
 the bounds $\alpha n\le d_u\le n$ imply
 \begin{equation}
 	\frac{1}{|S|}\sum_{u\in S}(1-p_u(S))
 	\ge \alpha[1-\rho(1-h)].
 	\label{eq:adaptive-escape}
 \end{equation}
 Thus every admissible strategy leaves a positive average probability
 of crossing the cut whenever $\rho(1-h)<1$. Individual vertices in
 $S$ may still assign probability zero to all their crossing edges.
 
 \paragraph{From proposals to accepted crossing links.}
 Let $a(S)$ denote the number of accepted links originating in $S$
 and ending in $V\setminus S$, counted with multiplicity. We state
 the cut bound in terms of a parameter $\gamma$ so that we can
 use it both for the explicit constants of
 Theorem~\ref{thm:near-uniform} and for larger biases.
 
 \begin{corollary}
 	\label{cor:near-uniform-outgoing-expansion}
 	Under the assumptions of Lemma~\ref{lem:near-uniform-endpoints},
 	suppose that constants $C\ge1$ and $0<\gamma\le1$ satisfy
 	\[
 	\frac{1}{|S|}\sum_{u\in S}\frac{p_u(S)}{1-q_\rho}
 	\le \min\left\{\frac{C|S|}{n},\,1-\frac{\gamma}{2}\right\}
 	\]
 	for every nonempty $S$ with $\VOL_G(S)\le\VOL_G(V\setminus S)$.
 	If
 	\[
 	d\ge\frac{264}{\gamma}\ln(16C^2),
 	\]
 	then, with probability at least $1-n^{-13}$, every such $S$
 	satisfies $a(S)>\gamma d|S|/4$.
 \end{corollary}
 
 \begin{proof}
 	The singleton case of~\eqref{eq:near-uniform-rejection} bounds the
 	probability that a given slot is still pending after $t$ rounds by
 	$q_\rho^t$. A union bound over the $nd$ slots gives almost-sure
 	completion.
 	
 	Fix $S$, write $s=|S|$, and index the $m=ds$ slots originating in
 	$S$ by $[m]$. Let $Z_i$ indicate that slot $i$ is eventually accepted
 	inside $S$, and put
 	\[
 	X=\sum_{i=1}^m Z_i=m-a(S),\qquad
 	r_i=\frac{p_{v_i}(S)}{1-q_\rho},\qquad
 	\mu=\frac1m\sum_{i=1}^m r_i.
 	\]
 	Since each vertex owns $d$ slots, the hypothesis gives
 	$\mu\le\min\{Cs/n,1-\gamma/2\}$. Moreover,
 	\eqref{eq:near-uniform-endpoints} gives, for every $J\subseteq[m]$,
 	\[
 	\pr(Z_i=1\text{ for every }i\in J)\le\prod_{i\in J}r_i.
 	\]
 	
 	We first obtain an exponential bound valid for every $s$. Expanding
 	$2^X=\prod_i(1+Z_i)$ and using the subset bound term by term gives
 	\[
 	\E[2^X]\le\prod_{i=1}^m(1+r_i)\le(1+\mu)^m,
 	\]
 	where the last inequality is the arithmetic--geometric mean
 	inequality. Hence
 	\[
 	\E[2^{-a(S)}]
 	\le\left(\frac{1+\mu}{2}\right)^m
 	\le e^{-\gamma m/4}.
 	\]
 	Applying Markov's inequality to $2^{-a(S)}$ gives
 	\begin{equation}
 		\pr\bigl(a(S)\le\gamma m/4\bigr)
 		\le e^{-(1-\ln 2)\gamma m/4}
 		\le e^{-\gamma m/16}.
 		\label{eq:adaptive-large-cut}
 	\end{equation}
 	
 	For small sets, write $x=s/n$ and suppose $x\le1/(16C^2)$.
 	Then $\mu\le Cx\le\sqrt{x}/4$. If $a(S)\le\gamma m/4$, at least
 	$k=\lceil(1-\gamma/4)m\rceil$ slots end inside $S$. A union bound
 	over the $k$-subsets of slots, followed by Maclaurin's inequality,
 	therefore gives
 	\begin{align*}
 		\pr\bigl(a(S)\le\gamma m/4\bigr)
 		&\le \sum_{\substack{J\subseteq[m]\\|J|=k}}
 		\prod_{i\in J}r_i
 		\le \binom{m}{k}\mu^k\\
 		&\le 2^m\left(\frac{\sqrt{x}}{4}\right)^{3m/4}
 		\le x^{3m/8},
 	\end{align*}
 	where $k\ge3m/4$ because $\gamma\le1$.
 	
 	To sum over the cuts, put $L=\ln(16C^2)$ and
 	$\eta=\gamma/(16L)$. The small-set estimate applies for
 	$x\le e^{-L}$. For $x>e^{-L}$, \eqref{eq:adaptive-large-cut}
 	gives $e^{-\gamma m/16}\le x^{\eta m}$. Since $\eta\le3/8$,
 	we obtain the common bound $x^{\eta ds}$ for each fixed $S$.
 	Our choice of $d$ gives $\eta d\ge33/2$. For $s\le n/2$,
 	\[
 	\binom ns\left(\frac sn\right)^{\eta ds}
 	\le \left(\frac sn\right)^{14s}
 	\le n^{-14},
 	\]
 	using $\binom ns\le(n/s)^{5s/2}$ and
 	$(s/n)^s\le1/n$. Summing over these sizes contributes at most
 	$n^{-13}/2$.
 	
 	A side of smaller host volume may have more than $n/2$ vertices.
 	For these sets we use~\eqref{eq:adaptive-large-cut} directly.
 	Their total failure probability is at most
 	\[
 	2^n e^{-\gamma dn/32}\le n^{-13}/2,
 	\]
 	since $\gamma d\ge264\ln16$ and $n\ge4$. This proves the
 	simultaneous bound.
 \end{proof}
 
 \begin{proof}[Proof of Theorem~\ref{thm:near-uniform}]
 	Recall that $\kappa=\alpha h$. Since $\varepsilon\le h/4$,
 	we have $\rho\le5/4$ and
 	\[
 	q_\rho=\frac{13\rho}{\alpha c}
 	\le\frac{\rho\kappa}{5}\le\frac{\kappa}{4}.
 	\]
 	Furthermore, \eqref{eq:adaptive-escape} gives
 	\[
 	\frac1s\sum_{u\in S}(1-p_u(S))
 	\ge\alpha\bigl[h-\varepsilon(1-h)\bigr]
 	\ge\frac{3\kappa}{4}.
 	\]
 	It follows that
 	\[
 	\frac1s\sum_{u\in S}\frac{p_u(S)}{1-q_\rho}
 	\le\frac{1-3\kappa/4}{1-\kappa/4}
 	\le1-\frac{\kappa}{2}.
 	\]
 	We also have $p_u(S)\le\rho s/(\alpha n)$ and
 	$\rho/(1-q_\rho)\le5/3$. Thus
 	Corollary~\ref{cor:near-uniform-outgoing-expansion} applies
 	with $\gamma=\kappa$ and $C=2/\alpha$, giving
 	$a(S)>\kappa d|S|/4$ simultaneously on the chosen sides of
 	all cuts, with probability at least $1-n^{-13}$.
 	
 	\medskip
 	\noindent\textbf{Conductance and degrees.}
 	Let $H$ be the undirected multigraph of accepted requests.
 	Every vertex originates $d$ links and receives at most $cd$, so
 	$d\le\deg_H(v)\le(c+1)d$. For a cut, take its side $S$ of smaller
 	host volume and write $a=a(S)$. Let $b$ count the accepted links
 	entering $S$ from its complement. The cut has $a+b$ edges, and
 	$S$ contains $ds-a$ internal edges. Consequently,
 	\[
 	\frac{|E_H(S,V\setminus S)|}{\VOL_H(S)}
 	=\frac{a+b}{2ds-a+b}
 	\ge\frac{a}{2ds-a}
 	\ge\frac{\kappa}{8-\kappa}.
 	\]
 	The smaller of the two output volumes is at most $\VOL_H(S)$,
 	so this inequality gives $\Phi(H)\ge\kappa/(8-\kappa)$.

 	\medskip
 	\noindent\textbf{Completion time and total requests.}
 	Let $K_t$ be the number of pending slots after round $t$, with
 	$K_0=nd$, and let $T$ be the completion round. By the singleton
 	case of~\eqref{eq:near-uniform-rejection} and $q_\rho\le1/4$,
 	\[
 	\E[K_{t+1}\mid\Ff_t]\le K_t/4,
 	\qquad
 	\pr(T>t)\le nd\,4^{-t}.
 	\]
 	To control the workload, condition on the history with $K_t=k\ge1$.
 	The $k$ fresh proposals are independent under this conditioning.
 	Changing one destination affects only its old and new receivers,
 	and changes the number accepted at each by at most $cd$. Thus
 	$K_{t+1}$ changes by at most $2cd$. The bounded-differences
 	inequality, as in Lemma~\ref{lem:irregular-runtime-work}, gives
 	\[
 	\pr(K_{t+1}>k/2\mid\Ff_t)
 	\le \exp\left(-\frac{k}{32c^2d^2}\right).
 	\]
 	
 	Put $N=nd$, $M=N/\ln n$, and
 	$t_\star=\lceil\ln(dn^4)/\ln4\rceil$.
 	Then $\pr(T>t_\star)\le n^{-3}$. A union bound over the first
 	$t_\star$ rounds shows that, except with probability at most
 	\[
 	t_\star\exp\left(-\frac{M}{32c^2d^2}\right)=o(n^{-3}),
 	\]
 	every round starting with at least $M$ pending slots reduces their
 	number by a factor of at least two. The requests issued in these
 	rounds sum to at most $2N$. Once fewer than $M$ slots remain,
 	each further round issues at most $M$ requests. Hence, on the
 	same event and $T\le t_\star$, the total number of requests is
 	at most $2N+Mt_\star=\Oo(n)$. The conductance bound fails with probability at most $n^{-13}$,
 	and the round and request bounds hold jointly with probability
 	$1-\Oo(n^{-3})$. A union bound gives the claimed guarantee.
 \end{proof}

 \paragraph{The full range of admissible bias.}
 The restriction $\varepsilon\le h/4$ lets us keep the explicit
 parameters of the uniform-sampling theorem. If $c$ and $d$ may
 depend on the remaining escape probability in
 \eqref{eq:adaptive-escape}, the same argument gives the following
 stronger conclusion.
 \begin{corollary}[Expansion under adaptive sampling]
 	\label{cor:adaptive-bias-threshold}
 	Let $\alpha,h\in(0,1]$ be fixed, and let $G$ be a simple graph on
 	$n\ge4$ vertices with $\delta(G)\ge\alpha n$ and $\Phi(G)\ge h$.
 	Suppose the adaptive sampling rule satisfies
 	\eqref{eq:near-uniform-envelope} for a fixed $\rho=1+\varepsilon\ge1$.
  	If $\rho(1-h)<1$, let $\beta=\alpha[1-\rho(1-h)]$. There are
 	positive integers $c,d$, depending only on $\alpha,h,\rho$, such
 	that the following holds with probability $1-\Oo(n^{-3})$.
    $\RAES$ terminates in $\Oo(\log n)$ rounds using
 	$\Oo(n)$ requests, and each node $v$ has degree between $d$ and $(c+1)d$ and the undirected spanning multigraph $H$ has conductance $\Phi(H)\ge{\beta}/{(8-\beta)}$.
 \end{corollary}
 \begin{proof}
 	Choose $c$ large enough that
 	$q_\rho=13\rho/(\alpha c)\le\min\{1/4,\beta/2\}$, and put
 	$C=\rho/[\alpha(1-q_\rho)]$. For every side $S$ of smaller host
 	volume, \eqref{eq:adaptive-escape} gives
 	\[
 	\frac1{|S|}\sum_{u\in S}\frac{p_u(S)}{1-q_\rho}
 	\le\frac{1-\beta}{1-q_\rho}
 	\le1-\frac{\beta}{2}.
 	\]
 	Also $p_u(S)/(1-q_\rho)\le C|S|/n$. We may therefore take
 	\[
 	d\ge\frac{264}{\beta}\ln(16C^2)
 	\]
 	and apply Corollary~\ref{cor:near-uniform-outgoing-expansion} with
 	$\gamma=\beta$. On the resulting event of probability at least
 	$1-n^{-13}$, the degree and conductance calculation in the proof of
 	Theorem~\ref{thm:near-uniform} gives $d\le\deg_H(v)\le(c+1)d$ for every
 	$v\in V$ and $\Phi(H)\ge\beta/(8-\beta)$. Since $q_\rho\le1/4$, the
 	completion-time and workload argument in the proof of
 	Theorem~\ref{thm:near-uniform} also applies and holds with probability
 	$1-\Oo(n^{-3})$. A union bound gives the desired guarantee.
 \end{proof}
 
 For $0<h<1$, the condition $\rho(1-h)<1$ is equivalent to
 $\varepsilon<h/(1-h)$. The two-clique family described earlier
 shows that equality can fail even for a fixed sampler. On that
 family, each vertex has a fraction $1-h$ of its neighbors in its
 own clique. At $\rho=1/(1-h)$, choosing uniformly among those
 internal neighbors satisfies~\eqref{eq:near-uniform-envelope}
 and gives every crossing edge probability zero.

\section{A direct probabilistic analysis of RAES on regular hosts}
\label{sec:problem}
In this section we prove
Theorem~\ref{thm:regular-multigraph-expansion}.
We use the rejection and accepted-destination bounds
already established in
Lemmas~\ref{lemma:slot_capacity} and~\ref{lem:endpoints}.
Since $G$ is $\Delta$-regular with $\Delta=\alpha n$,
its minimum degree is $\alpha n$, so both lemmas apply.

Throughout this section, set
\[
q=\frac{13}{\alpha c}\le\frac1{100}<1.
\]
Applying Lemma~\ref{lemma:slot_capacity} to one pending
slot, iterating over rounds, and taking a union bound
over all $nd$ slots gives
\[
\pr(T>t)\le ndq^t
\qquad\text{for every integer }t\ge0,
\]
where $T$ is the completion round.
Since $q<1$, the process terminates almost surely.

We now combine the accepted-destination bound of
Lemma~\ref{lem:endpoints} with the spectral assumption
on the host graph. This assumption gives a stronger
bound on the average probability that a fresh proposal
from a vertex in $S$ stays inside $S$, allowing us
to prove expansion for $d\ge44$.

\subsection{Expansion by a union bound}
In this section we prove that the graph produced by the RAES protocol has constant expansion. For a fixed set $S\subseteq V$ with $1\le|S|\le n/2$, we use
Lemma~\ref{lem:endpoints} to bound the probability that too many
outgoing links from $S$ are accepted inside $S$.  We start by bounding the average probability that a fresh proposal from a vertex in $S$ stays inside $S$. The following lemma combines the degree condition with the spectral assumption on the host graph. Recall that the host graph $G$ is a $\Delta$-regular graph and that $\lambda^\star\leq \alpha^2\Delta/100$, then it holds
\begin{lemma}\label{lem:mixing}
	For every $S\subseteq V$ such that $1\leq |S|\leq n/2$,
	\begin{equation}
		\Op = \frac{1}{|S|}\sum_{v\in S}\frac{|N(v)\cap S|}{\Delta}\leq \min\left\{\frac{|S|}{\alpha n},\frac{|S|}{n}+\frac{\alpha^2}{100}\right\}\leq \sqrt{\frac{|S|}{n}}
	\end{equation}
\end{lemma}
Here $\Op$ is the the probability that, after choosing a vertex uniformly from $S$, a uniformly sampled neighbor of that vertex also belongs to $S$.

We now show that, with high probability, every nonempty set $S\subseteq V$ of size at most $n/2$ sends a constant fraction of its $d|S|$ outgoing links outside $S$. Failure for a fixed set $S$ requires almost all of its slots to be accepted inside $S$. We bound the probability of this event
by applying Lemma~\ref{lem:endpoints} to each possible collection of such slots and summing over these collections. Together with the bound on the average internal proposal probability from Lemma~\ref{lem:mixing}, this gives a failure
probability small enough to take a union bound over all sets $S$. Thus, the desired property holds simultaneously for every such
set with high probability.
\begin{lemma}
	\label{lem:regular-outgoing-expansion}
	Under the assumptions of
	Theorem~\ref{thm:regular-multigraph-expansion},
	let $a(S)$ denote the number of accepted requests
	whose source lies in $S$ and whose destination
	lies in $V\setminus S$, counted with multiplicity.
	With probability at least $1-n^{-13}$,
	simultaneously for every $S\subseteq V$ with
	$1\le |S|\le n/2$, we have
	\[
	a(S)>\frac{d|S|}{100}.
	\]
\end{lemma}
When the protocol terminates, each vertex has exactly $d$ accepted
outgoing requests and at most $cd$ accepted incoming
requests.
The undirected multigraph $H$ keeps one edge for
each accepted request, counting parallel edges
separately. Therefore, $d\le\deg_H(v)\le(c+1)d$ for all $v \in V$. It remains to convert the outgoing-expansion guarantee
into a lower bound on the conductance of $H$.
\begin{lemma}\label{lem:undirected-expansion}
	Let $H$ be the undirected multigraph obtained from the accepted links of RAES.
	Then, with probability at least $1-n^{-13}$, we have $\Phi(H)\ge\frac{1}{199}$.
\end{lemma}
This completes the proof of
Theorem~\ref{thm:regular-multigraph-expansion}.

\section{Lower bounds below linear minimum degree}
\label{sec:sublinear}

Becchetti et al.~\cite[Section~5]{Becchetti_soda_2020} observed that,
on a regular host of degree $\Delta<n/c$, all neighbors of a vertex
may become saturated before it establishes its $d$ outgoing links.
On irregular hosts, a capacity obstruction can arise even when the
graph has $\Theta(n^2)$ edges and constant conductance. We first give
a family of graphs on which no execution of $\RAES$ can terminate. We then
modify the construction so that the host contains a bounded-degree
spanning expander and admits a legal execution that completes in one
round. Even on this modified host, uniform and near-uniform sampling
can require many rounds and requests.

\begin{proposition}\label{prop:sublinear-capacity}
	For every $1\le k<m$, there is a simple graph $G_0$
	on $n=2m$ vertices with $\binom{m}{2}+mk$ edges, $\delta(G_0)=k$,
	and $\Phi(G_0)\ge 1/6$. For every choice of positive integers $c,d$
	such that $m>ck$, no execution of $\RAES$ on $G_0$ can fill all its
	slots, regardless of the neighbor sampler.
\end{proposition}

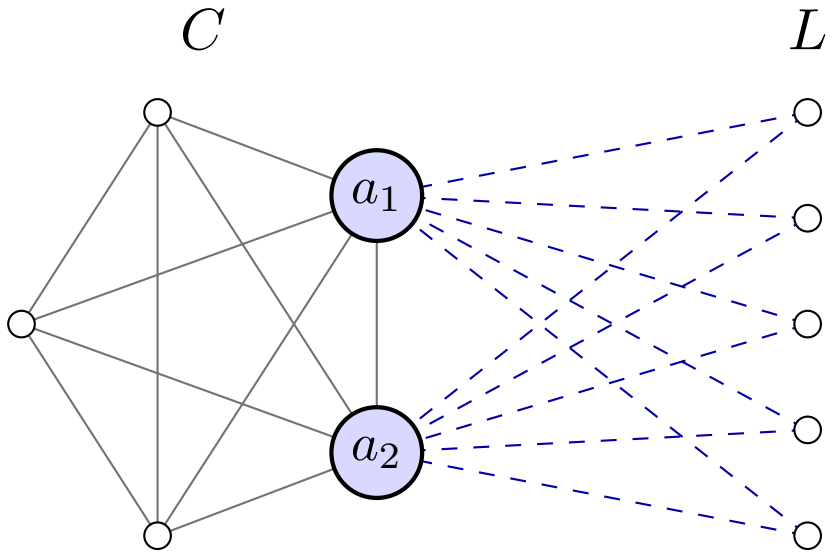
\begin{figure}[t!]
	\centering
	\begin{tikzpicture}[
		vertex/.style={
			circle, draw=black, fill=white, minimum size=5pt, inner sep=0pt
		},
		receiver/.style={
			circle, draw=black, thick, fill=blue!15,
			minimum size=6mm, inner sep=1pt, font=\small
		},
		clique edge/.style={draw=black!55, thin},
		crossing edge/.style={draw=blue!65!black, thin, dashed}
		]
		
		\coordinate (a1) at (0, 0.85);
		\coordinate (a2) at (0,-0.85);
		\coordinate (b1) at (-1.45, 1.40);
		\coordinate (b2) at (-2.35, 0);
		\coordinate (b3) at (-1.45,-1.40);
		
		\foreach \i/\y in {1/1.40, 2/0.70, 3/0, 4/-0.70, 5/-1.40}
		\coordinate (l\i) at (2.85,\y);
		
		\node at (-1.15,1.95) {$C$};
		\node at (2.85,1.95) {$L$};
		
		\draw[clique edge] (a1) -- (a2);
		\draw[clique edge] (b1) -- (b2) -- (b3) -- cycle;
		\foreach \a in {a1,a2}
		\foreach \b in {b1,b2,b3}
		\draw[clique edge] (\a) -- (\b);
		
		\foreach \i in {1,...,5}
		\foreach \a in {a1,a2}
		\draw[crossing edge] (l\i) -- (\a);
		
		\foreach \b in {b1,b2,b3}
		\node[vertex] at (\b) {};
		\foreach \i in {1,...,5}
		\node[vertex] at (l\i) {};
		\node[receiver] at (a1) {$a_1$};
		\node[receiver] at (a2) {$a_2$};
		
	\end{tikzpicture}
	\caption{The host in Proposition~\ref{prop:sublinear-capacity}
		for $m=5$ and $k=2$. Every vertex of $L$ must establish its
		outgoing links at one of the two receivers in $A=\{a_1,a_2\}$.
		For $c=2$, these receivers can accept at most $4d$ links in
		total, while $L$ requires $5d$.}
	\label{fig:sublinear-capacity}
\end{figure}

\begin{proof}
	Let $C$ be a clique of size $m$ and let $L$ be an independent set
	of size $m$. Choose a set $A\subset C$ of size $k$ and give every
	vertex of $L$ exactly the same neighborhood $A$, as illustrated in
	Figure~\ref{fig:sublinear-capacity}. The resulting graph has
	$\binom{m}{2}+mk$ edges. Every vertex of $L$ has degree $k$, and
	every vertex of $C$ has degree at least $m-1\ge k$. Thus
	$\delta(G_0)=k$.
	
	The vertices of $L$ must establish $dm$ outgoing links, all of
	which must end in $A$. Together, the vertices of $A$ can accept
	at most $cdk$ incoming links. Hence completion is impossible
	whenever $m>ck$.
	
	It remains to verify the conductance bound. Fix a nontrivial cut
	and let $S$ be a side containing at most $m/2$ vertices of $C$.
	Write $t=|S\cap C|$. The clique contributes
	\[
	B_C=t(m-t)\ge \frac{mt}{2}
	\]
	crossing edges. Let $B_L$ be the number of crossing edges between
	$L$ and $A$. At most $mt$ edges between $L$ and $A$ have both
	endpoints in $S$, since there are at most $t$ choices for their
	endpoint in $A$ and at most $m$ choices for their endpoint in $L$.
	Therefore
	\[
	\VOL_{G_0}(S)
	\le (m-1)t+2mt+B_L
	\le 6(B_C+B_L).
	\]
	The cut has $B_C+B_L$ crossing edges, and its smaller side by volume
	has volume at most $\VOL_{G_0}(S)$. Since the cut was arbitrary,
	$\Phi(G_0)\ge 1/6$.
\end{proof}

On this family, completion requires $c\ge n/(2\delta(G_0))$.
Thus, for fixed $c$, every choice $k=o(n)$ makes completion
impossible for all sufficiently large $n$. We next show that the
linear request bound can fail even when the host contains a
bounded-degree spanning expander and has enough receiver capacity
for every slot to be filled.

\begin{theorem}\label{thm:sublinear-work}
	Fix positive integers $c,d$ and a constant $\rho\ge 1$. Let $k=k(n)$
	be an integer-valued function with $k=o(n)$.
	For every sufficiently large even $n$, there is a simple graph $G$
	with $\Theta(n^2)$ edges, $\delta(G)=k+\Oo(1)$, and $\Phi(G)\ge 1/12$
	that contains a bounded-degree spanning expander.
	
	Suppose that, the requests sample independently and a request
	from $u$ selects each neighbor with probability at most
	$\rho/\deg_G(u)$. Then, with probability $1-\exp(-\Omega(n))$,
	$\RAES$ on $G$ either fails to terminate or uses $\Omega(nk)$ requests
	and takes $\Omega(k)$ rounds to complete.
\end{theorem}

\begin{proof}
	Write $n=2m$ and partition the vertex set into two sets $L$ and $C$
	of size $m$. Fix a bounded-degree spanning expander $X$ on this
	vertex set and a perfect matching $P$ between $L$ and $C$. Such an
	$X$ exists for every sufficiently large $n$ by applying
	Corollary~\ref{cor:dense-hosts} to $K_n$. Let $D$ be a constant,
	independent of $n$, that bounds the maximum degree of $X\cup P$.
	
	It suffices to prove the claim for $k\ge\lceil\rho D\rceil$.
	Indeed, for an arbitrary positive integer-valued $k=o(n)$, put
	$K=\max\{k,\lceil\rho D\rceil\}$. Then $K=o(n)$ and $K=k+\Oo(1)$.
	A construction for $K$ therefore has minimum degree $k+\Oo(1)$,
	and its lower bounds of $\Omega(nK)$ requests and $\Omega(K)$ rounds
	imply the claimed bounds for $k$.
	
	Henceforth assume $k\ge\lceil\rho D\rceil$. Take $G_0$ from
	Proposition~\ref{prop:sublinear-capacity} with $|A|=k$, and let
	$G$ be the simple graph obtained as the union of $G_0$, $X$, and $P$.
	
	The graph $G$ contains $X$ and admits an execution of the protocol that
	completes in one round. Indeed, if every vertex sends all $d$ of
	its requests to its neighbor in $P$, then every vertex receives
	exactly $d\le cd$ requests and accepts them all.
	
	The clique in $G_0$ gives $G$ its $\Theta(n^2)$ edges. Each vertex
	gains at most $D$ neighbors, so $k\le\delta(G)\le k+D$. Moreover,
	for every $S\subseteq V$,
	\[
	\VOL_G(S)
	\le \VOL_{G_0}(S)+D|S|
	\le (1+D/k)\VOL_{G_0}(S).
	\]
	Adding edges preserves all the crossing edges of every cut. Applying
	the volume estimate to both sides of each cut therefore yields
	\[
	\Phi(G)\ge \frac{\Phi(G_0)}{1+D/k}\ge \frac1{12}
	\]
	for all sufficiently large $n$.
	
	We now bound the number of requests needed for completion. At most
	$cdk$ incoming links can be accepted in $A$. Hence the vertices
	of $L$ must establish at least
	\[
	dm-cdk=d(m-ck)\ge \frac{dm}{2}
	\]
	links to vertices outside $A$, where the inequality holds for all
	sufficiently large $n$ because $k=o(n)$. Every vertex of $L$ has
	$k$ neighbors in $A$ and at most $D$ neighbors outside $A$.
	Consequently, after every history, a fresh request from $L$ has
	probability at most $p=\rho D/k$ of selecting a vertex outside $A$.
	
	Order the requests from $L$ by round, breaking ties by a fixed
	ordering of the slots. Conditional independence within each round
	ensures that the bound $p$ continues to hold after the preceding
	draws in that round have been exposed. Set
	\[
	M=\left\lfloor\frac{dmk}{8\rho D}\right\rfloor.
	\]
	Among the first $M$ requests from $L$, the number that select a
	vertex outside $A$ is stochastically dominated by
	$Y\sim\operatorname{Bin}(M,p)$, counting unissued requests as zero.
	To see this, generate the destination of the $j$th request using a
	fresh uniform random variable $U_j$ on $[0,1]$, placing the
	neighbors outside $A$ first. Selecting such a neighbor then requires
	$U_j\le p$.
	
	Since $\E[Y]\le dm/8$, a Chernoff bound gives
	\[
	\pr(Y\ge dm/2)
	\le \left(\frac{e\,\E[Y]}{dm/2}\right)^{dm/2}
	\le (e/4)^{dm/2}
	= \exp(-\Omega(n)).
	\]
	Except on this event, the first $M$ requests from $L$ contain too
	few proposals outside $A$ for completion. Thus any execution that
	completes must issue more than $M=\Theta(nk)$ requests. Since $L$
	can issue at most $dm$ requests per round, such an execution also
	requires $\Omega(k)$ rounds.
\end{proof}

In particular, taking $k=\lfloor m/\log m\rfloor$ gives hosts of
minimum degree $\Theta(n/\log n)$ that contain a bounded-degree
spanning expander. Even under uniform sampling, with high probability
$\RAES$ either fails to terminate or uses $\Omega(n^2/\log n)$
requests and takes $\Omega(n/\log n)$ rounds to complete.

\paragraph{AI methodology.}
We used OpenAI GPT-6 to assist with proofs and exposition. The key ideas originated with the author and preliminary results where formulated early in 2025 in a similar model and a more relaxed setting.  GPT-6 materially affected the understanding of the encoding arguments proof of Becchetti et al.~\cite{Becchetti_soda_2020}. GPT 6 pointed at Maclaurin's inequality as a substitute for our previous version of the proof that used a longer exponential-moment argument. GPT 6 has been used to find the lower bound in Section~\ref{sec:sublinear} and to test different values of $d$ and $c$ in some subclass of host graphs. The author verified the correctness and originality of all content, including references.
\paragraph{Acknowledgments.} This work has been supported by QuantERA project QNA, by the Research Council of Finland, Grant 380757, and co-funded by the European Commission and in part by the Research Council of Finland, Grant 363558.

\newpage
\bibliographystyle{alphaurl}
\bibliography{da_dyn}
\newpage
\appendix

\begin{center}
	{\LARGE \textbf{Appendix}}
\end{center}

\section{Technical tools}

\begin{lemma}[Maclaurin's inequality]
	\label{lem:maclaurin}
	Let $m\ge1$ be an integer and let $a_1,\ldots,a_m$
	be nonnegative real numbers.
	For each integer $k$ with $1\le k\le m$, define
	the $k$th elementary symmetric mean by
	\[
	E_k(a_1,\ldots,a_m)
	=
	\frac{1}{\binom{m}{k}}
	\sum_{\substack{J\subseteq[m]\\|J|=k}}
	\prod_{i\in J}a_i.
	\]
	Then
	\[
	E_k(a_1,\ldots,a_m)^{1/k}
	\le E_1(a_1,\ldots,a_m)
	=\frac1m\sum_{i=1}^m a_i.
	\]
	Equivalently,
	\[
	\sum_{\substack{J\subseteq[m]\\|J|=k}}
	\prod_{i\in J}a_i
	\le
	\binom{m}{k}
	\left(\frac1m\sum_{i=1}^m a_i\right)^k.
	\]
\end{lemma}
See~\cite[Theorem~52, p.~52]{HLP1952};
the formulation for nonnegative entries follows
from the strictly positive case by continuity.

The following lemma is ahout the exponential-moment argument for
dependent indicators used in our expansion proof. It follows the
approach of Panconesi and Srinivasan~\cite{PanconesiSrinivasan1997}.
\begin{lemma}[A Chernoff bound for dependent indicators]
	\label{lem:subset-chernoff}
	Let $Z_1,\ldots,Z_m$ be indicator random variables, and suppose that
	there are numbers $r_1,\ldots,r_m\ge0$ such that, for every
	$J\subseteq[m]$,
	\[
	\pr\bigl(Z_i=1 \text{ for every } i\in J\bigr)
	\le \prod_{i\in J}r_i.
	\]
	Write $X=\sum_{i=1}^m Z_i$ and $\mu=m^{-1}\sum_{i=1}^m r_i$.
	Then, for every $z>1$ and every $0\le t\le m$,
	\[
	\pr(m-X\le t)
	\le z^t\left(\frac{1+(z-1)\mu}{z}\right)^m.
	\]
\end{lemma}

\begin{proof}
	Since $z^{Z_i}=1+(z-1)Z_i$ and $z-1>0$, expanding the product
	and applying the hypothesis to each term gives
	\begin{align*}
		\E[z^X]
		&= \sum_{J\subseteq[m]}(z-1)^{|J|}
		\pr\bigl(Z_i=1 \text{ for every } i\in J\bigr) \\
		&\le \prod_{i=1}^m \bigl(1+(z-1)r_i\bigr)
		\le \bigl(1+(z-1)\mu\bigr)^m,
	\end{align*}
	where the last step follows from the arithmetic-geometric mean inequality.
	On the event $m-X\le t$, we have $z^X\ge z^{m-t}$.
	Markov's inequality gives
	$\pr(m-X\le t)\le z^{t-m}\E[z^X]$.
\end{proof}

\begin{lemma}[McDiarmid's bounded-differences inequality~\cite{concentration_of_measure}]
	\label{lem:bounded-differences}
	Let $\mathcal{F}$ be a $\sigma$-algebra, and let $Y_1,\ldots,Y_k$
	be independent conditional on $\mathcal{F}$. Let
	$W=f(Y_1,\ldots,Y_k)$, where changing only the $i$th coordinate
	of $f$ changes its value by at most $c_i$. If
	$\sum_{i=1}^k c_i^2>0$, then for every $t>0$,
	\[
	\pr\!\left(
	W-\E[W\mid\mathcal{F}]\ge t
	\,\middle|\,\mathcal{F}
	\right)
	\le
	\exp\left(-\frac{2t^2}{\sum_{i=1}^k c_i^2}\right).
	\]
\end{lemma}

\section{Missing proofs}

\begin{proof}[Proof of Lemma~\ref{lem:irregular-runtime-work}]
	Let $\Ff_t$ denote the complete history through round $t$,
	and let $K_t$ be the number of pending slots after that
	round, with $K_0=N$.
	
	Fix a history and a pending slot $i$ originating at $v_i$.
	Reveal the current proposals of every other pending slot,
	and denote this information by $\Ii$.
	For each receiver $w$, let $b_w$ be its previously accepted
	incoming load plus the number of revealed proposals
	directed to it. Then
	\[
	\sum_{w\in V}b_w=N-1.
	\]
	Since $cd$ is an integer, the remaining proposal is rejected
	exactly when it reaches a receiver in
	\[
	B=\{w\in V:b_w\ge cd\}.
	\]
	Consequently,
	\[
	|B|\le\frac{N-1}{cd}<\frac{n}{c}.
	\]
	The proposal of slot $i$ remains uniform over $N(v_i)$,
	so the minimum-degree assumption gives
	\[
	\pr(\text{slot $i$ is rejected}\mid\Ii)
	=
	\frac{|N(v_i)\cap B|}{\deg(v_i)}
	\le\frac{|B|}{\alpha n}
	\le q_0.
	\]
	Let $P_t$ be the set of pending slots after round $t$.
	For each $i\in P_t$, let $J_i$ indicate that its next
	proposal is rejected, and let $\mathbf Y_{-i}$ denote
	the current destinations of all other pending slots.
	The preceding rejection bound gives
	\[
	\E[J_i\mid\Ff_t,\BY_{-i}]
	=
	\pr(J_i=1\mid\Ff_t,\BY_{-i})
	\le q_0.
	\]
	Since $K_{t+1}=\sum_{i\in P_t}J_i$ and $P_t$ is
	determined by $\Ff_t$, we obtain
	\begin{align*}
		\E[K_{t+1}\mid\Ff_t]
		&=
		\sum_{i\in P_t}\E[J_i\mid\Ff_t]\\
		&=
		\sum_{i\in P_t}
		\E\left[
		\E[J_i\mid\Ff_t,\BY_{-i}]
		\,\middle|\,\Ff_t
		\right]\\
		&\le
		\sum_{i\in P_t}q_0
		=q_0|P_t|
		=q_0K_t.
	\end{align*}
	Thus $\E[K_t]\le Nq_0^t$, and
	\[
	\pr(T>t)=\pr(K_t\ge1)\le Nq_0^t.
	\]
	Since $q_0<1$, this gives an almost-sure completion.
	Furthermore, $W=\sum_{t\ge0}K_t$, so it follows that
	\[
	\E[W]
	=\sum_{t\ge0}\E[K_t]
	\le N\sum_{t\ge0}q_0^t
	=\frac{N}{1-q_0}.
	\]
	We now follow the bounded-differences argument of
	Becchetti et al.~\cite[Lemma~3.2]{Becchetti_soda_2020}.
	Condition on any history with $K_t=k\ge1$.
	The next pending count $K_{t+1}$ is a function of the
	$k$ independent current proposals.
	Changing one proposal affects only its old and new
	receivers. At each affected receiver, the number of
	accepted current requests changes by at most $cd$.
	Hence $K_{t+1}$ changes by at most $2cd$.
	Thus, the bounded-differences inequality, together with
	$\E[K_{t+1}\mid\Ff_t]\le q_0k$, gives
	\[
	\pr(K_{t+1}>2q_0k\mid\Ff_t)
	\le
	\exp\left(
	-\frac{2(q_0k)^2}{k(2cd)^2}
	\right)
	=
	\exp\left(
	-\frac{q_0^2k}{2c^2d^2}
	\right).
	\]
	This calculation does not require the proposals to have
	identical distributions, so different host degrees cause no additional difficulty. We set $\beta=2q_0<1$,
	$M=\frac{N}{\ln n}$, and $t_\star=
	\left\lceil
	\frac{\ln(dn^4)}{\ln(1/q_0)}
	\right\rceil$.
	Then $t_\star=\Oo(\log n)$ and $\pr(T>t_\star)\leq n^{-3}$.
	Whenever $K_t\geq M$, the probability that
	$K_{t+1}>\beta K_t$, conditional on the entire history,
	is at most
	\[
	\exp\left(
	-\frac{q_0^2M}{2c^2d^2}
	\right).
	\]
	A union bound over the first $t_\star$ rounds shows that,
	except with probability at most
	\[
	t_\star\exp\left(
	-\frac{q_0^2M}{2c^2d^2}
	\right)
	=o(n^{-3}),
	\]
	the pending request count decreases by a factor at most $\beta$ in every such round.
	
	Now we work on this event and on $T\le t_\star$.
	Before the pending count first falls below $M$, the
	numbers of requests are bounded by a geometric sequence
	starting at $N$. Once the count is below $M$, it stays below $M$, because accepted slots never become pending
	again. Thus,
	\[
	W
	\le
	\sum_{t=0}^{\infty}N\beta^t+Mt_\star
	=
	\frac{N}{1-\beta}+\frac{Nt_\star}{\ln n}
	=\Oo(n).
	\]
	Both conclusions hold with probability
	$1-\Oo(n^{-3})$.
\end{proof}
\begin{proof}[Proof of Lemma~\ref{lem:mixing}]
	We start with the bound $\Op\leq |S|/(\alpha n)$. Let us fix a node $v\in S$, let $s=|S|$. Since $S$ contains $s$ vertices, $v$ can have at most $s$ neighbors inside $S$, thus $|N(v)\cap S|\leq s$. A new random choice of a neighbor made by a pending slot from $v$ in the current round chooses uniformly among its $\Delta$ neighbors. Thus, the probability of staying inside $S$ is 
	\[
	p_v^\bad = \frac{|N(v)\cap S|}{\Delta}\leq \frac{s}{\Delta} = \frac{s/n}{\Delta/n} = \frac{s}{\alpha n},
	\]
	where we used $\Delta = \alpha n$. This holds for every $v\in S$, so averaging over those nodes preserves the bound
	\[
	\Op = \frac{1}{s}\sum_{v\in S}p_v^\bad\leq \frac{1}{s}\sum_{v\in S}\frac{s}{\alpha n} = \frac{s}{\alpha n}.
	\]
	The high level idea, is that a small set contains only a limited number of possible destinations.
	We now prove the second bound, $\Op\le s/n+\alpha^2/100$. First, we express $\Op$ in terms of the number of edges with both endpoints in $S$.
	Let $|E(S,S)|$ be the number of undirected edges with both endpoints in $S$. Then, 
	\[
	\sum_{v\in S}|N(v)\cap S| = 2\ |E(S,S)|.
	\]
	Substituting this identity in the definition of $\Op$ gives
	\[
	\Op
	=
	\frac{1}{s\Delta}
	\sum_{v\in S}|N(v)\cap S|
	=
	\frac{2|E(S,S)|}{s\Delta}.
	\]
	Now we use the assumptions on the spectral properties of the host dense graph. To this end, let $\BONE_S$ be the vector with one coordinate for each vertex that has value $1$ if $v\in S$ and $0$ otherwise. Since exactly $s$ coordinates equal $1$, the average of its coordinates is $s/n$. Observe that we can write $\BONE_S = (s/n)\BONE +\by$ where $\by = \BONE_S-(s/n)\BONE$ and thus $\by \perp \BONE$. Let $A$ be the adjacency matrix of the host graph $G$. Now we can express $2\ |E(S,S)| = \BONE_S^\trans A\BONE_S$ and by substituting $\BONE_S = (s/n)\BONE+\by$ we get
	\begin{align*}
		2\ |E(S,S)| &= \left(\frac{s}{n}\BONE+\by \right)^T A\left(\frac{s}{n}\BONE+\by\right)\\& = \underbrace{\left(\frac{s}{n}\right)^2\BONE^\trans A \BONE}_{={\Delta s^2}/{n}} +  \underbrace{\frac{2s}{n}\BONE^\trans A\by}_{ = 0} + \by^\trans A\by\\& = \frac{\Delta s^2}{n}+ \by^\trans A \by\\ &\leq \frac{\Delta s^2}{n}+\lambda^\star ||\by||^2.
	\end{align*}
	The vector $\by$ has $s$ coordinates equal to $1-s/n$
	and $n-s$ coordinates equal to $-s/n$. Hence,
	\[
	\|\by\|^2
	=
	s\left(1-\frac{s}{n}\right)^2
	+(n-s)\left(\frac{s}{n}\right)^2
	=
	s-\frac{s^2}{n}
	\le s.
	\]
	Plugging it in the above bound, we get 
	\[
	2\ |E(S,S)|\leq \frac{\Delta s^2}{n}+\lambda^\star ||\by||^2\leq \frac{\Delta s^2}{n}+\lambda^\star s.
	\]
	By dividing everything by $s\Delta$ we get $\Op\leq s/n +\lambda^\star/\Delta$ and using the assumptions $\lambda^\star \leq \alpha^2 \Delta/100$ we get $\Op\leq s/n + \alpha^2/100$. Combining the two bounds gives
	\[
	\Op\le
	\min\left\{
	\frac{s}{\alpha n},
	\frac{s}{n}+\frac{\alpha^2}{100}
	\right\}.
	\]
	It remains to show that $\Op\le\sqrt{s/n}$.
	If $s/n\le\alpha^2$, then the first bound gives
	\[
	\Op\le\frac{s}{\alpha n}\le\sqrt{\frac{s}{n}}.
	\]
	Otherwise, $\alpha^2<s/n$, so the second bound gives
	\[
	\Op
	\le\frac{s}{n}+\frac{\alpha^2}{100}
	\le\frac{101}{100}\frac{s}{n}
	\le\frac{101}{100\sqrt{2}}\sqrt{\frac{s}{n}}
	\le\sqrt{\frac{s}{n}},
	\]
	where we used $s/n\le1/2$.
\end{proof}

\begin{proof}[Proof of Lemma~\ref{lem:regular-outgoing-expansion}]
	Let us fix a set $S$ with $s=|S|$ and $1\leq s\leq n/2$. Recall that $S$'s vertices own $ds$ slots, and index the $ds$ slots owned by vertices of $S$ by $[ds]$, and let $v_i$ be the source of slot $i$.
	
	Let $X$ denote the number of these slots eventually accepted inside $S$, and let $a(S)$ denote the number eventually accepted outside $S$. Since the process terminates almost surely, $X+a(S)=ds$ almost surely. Thus, setting $k=\left\lceil{99ds}/{100}\right\rceil$, we have
	\[
	\pr\left(a(S)\leq\frac{ds}{100}\right)=\pr(X\geq k).
	\]
	For each slot $i\in[ds]$, define
	\[
	p_i=\frac{|N(v_i)\cap S|}{\Delta}.
	\]
	For any fixed set $I\subseteq[ds]$ of $k$ slots,
	we apply Lemma~\ref{lem:endpoints} with target set $S$
	for every slot in $I$ and obtain
	\[
	\pr\bigl(\text{all slots in }I
	\text{ are eventually accepted inside }S\bigr)
	\leq (1-q)^{-k}\prod_{i\in I}p_i.
	\]
	If $X\geq k$, then there exists a set $I\subseteq[ds]$ of $k$ slots that are all eventually accepted inside $S$.
	A union bound over all such sets gives
	\begin{align*}
		\pr(X\geq k)
		&\leq
		\sum_{\substack{I\subseteq[ds]\\|I|=k}}
		\pr\bigl(\text{all slots in }I
		\text{ are eventually accepted inside }S\bigr)\\
		&\le
		(1-q)^{-k}
		\sum_{\substack{I\subseteq[ds]\\|I|=k}}
		\prod_{i\in I}p_i.
	\end{align*}
	Now we apply Maclaurin's inequality~\cite{HLP1952} to the sum of products above,
	\[
	\left(
	\frac{1}{\binom{ds}{k}}
	\sum_{\substack{I\subseteq[ds]\\|I|=k}}
	\prod_{i\in I}p_i
	\right)^{1/k}
	\leq
	\frac{1}{ds}\sum_{i=1}^{ds}p_i =\frac{1}{ds}\sum_{v\in S}
	d\,\frac{|N_G(v)\cap S|}{\Delta}
	=\Op.
	\]
	Raising both sides to the $k$-th power and multiplying
	by $\binom{ds}{k}$ gives
	\[
	\sum_{\substack{I\subseteq[ds]\\|I|=k}}
	\prod_{i\in I}p_i
	\leq
	\binom{ds}{k}\Op^{\,k}.
	\]
	And putting all together we get,
	\[
	\pr(X\geq k)
	\leq
	\binom{ds}{k}
	\left(\frac{\Op}{1-q}\right)^k.
	\]
	We next control the factor $\binom{ds}{k}$ from the
	union bound. Since $k\geq 99ds/100$, choosing $k$ slots
	is equivalent to choosing at most $ds/100$ slots to leave out.
	We exploit this observation to obtain a sharper bound
	than the general bound $\binom{ds}{k}\le2^{ds}$. To this end let $r=ds-k$, since $k=\lceil99ds/100\rceil$, we have
	$0\le r\le ds/100$ and $\binom{ds}{k}=\binom{ds}{r}$.
	By the binomial theorem,
	\[
	\binom{ds}{r}
	\left(\frac1{100}\right)^r
	\left(\frac{99}{100}\right)^{ds-r}
	\le
	\left(\frac1{100}+\frac{99}{100}\right)^{ds}
	=1.
	\]
	Consequently,
	\begin{align*}
		\binom{ds}{k}
		&\le 100^r\left(\frac{100}{99}\right)^{ds-r}\\
		&=\left(\frac{100}{99}\right)^{ds}99^r\\
		&\le\left(\frac{100}{99}\,99^{1/100}\right)^{ds}
		\le 2^{ds/10},
	\end{align*}
	where the last inequality follows from
	\[
	\log\left(\frac{100}{99}\,99^{1/100}\right)
	<\frac1{10}.
	\]
	Finally, Lemma~\ref{lem:mixing} gives
	$\Op\leq\sqrt{s/n}$. Since $0<s/n\leq1/2$ and
	$k\ge99ds/100$, we obtain
	\[
	\pr(X\geq k)
	\leq
	2^{ds/10}(1-q)^{-k}\left(\frac{s}{n}\right)^{k/2}
	\le
	2^{ds/10}(1-q)^{-k}\left(\frac{s}{n}\right)^{99ds/200}.
	\]
	It remains to bound the factor $(1-q)^{-k}$.
	Since $q=13/(\alpha c)\leq 1/100$ and $k\leq ds$,
	\[
	(1-q)^{-k}
	\leq\left(\frac{100}{99}\right)^k
	\leq\left(\frac{100}{99}\right)^{ds}
	\leq 2^{ds/50},
	\]
	where the last inequality follows from
	\[
	\log\left(\frac{100}{99}\right)
	<\frac1{50}.
	\]
	Putting all these bounds together gives
	\[
	\pr(X\geq k)
	\le
	2^{ds/10+ds/50}\left(\frac{s}{n}\right)^{99ds/200}
	=
	2^{3ds/25}\left(\frac{s}{n}\right)^{99ds/200}.
	\]
	Since $s/n\leq1/2$, we have $2\leq n/s$, and hence
	\[
	\pr(X\ge k)
	\le
	2^{3ds/25}\left(\frac{s}{n}\right)^{99ds/200}
	\le
	\left(\frac{s}{n}\right)^{-3ds/25}\left(\frac{s}{n}\right)^{99ds/200}
	=
	\left(\frac{s}{n}\right)^{3ds/8}.
	\]
	Recalling that 
	$\{X\ge k\}=\{a(S)\le ds/100\}$, we conclude that
	\[
	\pr\left(a(S)\le\frac{ds}{100}\right)
	\le
	\left(\frac{s}{n}\right)^{3ds/8}.
	\]
	Now that we have a bound for a fixed set $S$, first we apply the union bound over all sets $S$ of size $s$ and obtain
	\begin{align*}
		\pr\left(\exists S \, :\, |S| = s, a(S)\le\frac{ds}{100}\right)\leq \binom{n}{s}\left(\frac{s}{n}\right)^{3ds/8}
	\end{align*}
	And by union bounding over all the values of $1\leq s\leq n/2$ we get
	\begin{align*}
		\pr\left(\exists S \, :\, 1\leq |S|\leq n/2, a(S)\le\frac{ds}{100}\right)\leq \sum_{s = 1}^{n/2}\binom{n}{s}\left(\frac{s}{n}\right)^{3ds/8}
	\end{align*}
	For $1\le s\le n/2$, the standard binomial bound gives
	\[
	\binom{n}{s}\le\left(\frac{en}{s}\right)^s.
	\]
	Since $n/s\ge2$ and $e<2^{3/2}$, we obtain
	\[
	\binom{n}{s}
	\le\left(\frac{n}{s}\right)^{5s/2}.
	\]
	Consequently, using $d\ge44$,
	\begin{align*}
		\binom{n}{s}\left(\frac{s}{n}\right)^{3ds/8}
		&\leq
		\left(\frac{s}{n}\right)^{(3d/8-5/2)s}\\
		&\leq
		\left(\frac{s}{n}\right)^{14s}.
	\end{align*}
	A union bound over all sets $S\subseteq V$ with
	$1\le |S|\le n/2$ therefore shows that the probability that
	at least one such set satisfies $a(S)\le d|S|/100$
	is at most
	\[
	\sum_{s=1}^{\lfloor n/2\rfloor}
	\binom ns\left(\frac sn\right)^{3ds/8}
	\le
	\sum_{s=1}^{\lfloor n/2\rfloor}
	\left(\frac sn\right)^{14s}.
	\]
	For every integer $1\le s\le n/2$, we have
	$s/n\le1/2$ and $s\le2^{s-1}$. Hence,
	\[
	\left(\frac sn\right)^s
	=
	\frac{s}{n}\left(\frac sn\right)^{s-1}
	\le
	\frac{s}{n\,2^{s-1}}
	\le\frac1n.
	\]
	It follows that
	\[
	\sum_{s=1}^{\lfloor n/2\rfloor}
	\left(\frac sn\right)^{14s}
	\le
	\sum_{s=1}^{\lfloor n/2\rfloor}n^{-14}
	\le n^{-13}.
	\]
	Consequently, with probability at least $1-n^{-13}$,
	every set $S\subseteq V$ with $1\le |S|\le n/2$
	simultaneously satisfies
	\[
	a(S)>\frac{d|S|}{100}.
	\]
\end{proof}
\begin{proof}[Proof of Lemma~\ref{lem:undirected-expansion}]
	By the preceding outgoing-link bound, with probability at least
	$1-n^{-13}$, every nonempty set $S\subseteq V$ with $|S|\le n/2$
	satisfies $a(S)>d|S|/100$. 
	Consider an arbitrary nontrivial cut, and let $S$ be a side
	with $s=|S|\le n/2$. Write $a=a(S)$, and let $b$ denote
	the number of accepted links directed from $V\setminus S$
	into $S$.
	
	After forgetting orientations and keeping the edge multiplicities,
	the number of edges crossing the cut is $|E_H(S,V\setminus S)|=a+b$. The vertices in $S$ initiate exactly $ds$ accepted links,
	of which $ds-a$ have both endpoints in $S$. Therefore, $\VOL_H(S)
	=2(ds-a)+(a+b)
	=2ds-a+b$.

	Since $b\ge0$ and $a\le ds$,
	\[
	\frac{|E_H(S,V\setminus S)|}{\VOL_H(S)}
	=
	\frac{a+b}{2ds-a+b}
	\ge
	\frac{a}{2ds-a}.
	\]
	Using $a>ds/100$, we obtain
	\[
	\frac{a}{2ds-a}
	\ge
	\frac{ds/100}{2ds-ds/100}
	=
	\frac1{199}.
	\]
	
	Finally, since
	\[
	\min\{\VOL_H(S),
	\VOL_H(V\setminus S)\}
	\le \VOL_H(S),
	\]
	we conclude that
	\[
	\frac{|E_H(S,V\setminus S)|}
	{\min\{\VOL_H(S),
		\VOL_H(V\setminus S)\}}
	\ge\frac1{199}.
	\]
	The cut was arbitrary, so $\Phi(H)\ge1/199$ on the assumed
	event, which occurs with probability at least $1-n^{-13}$.
\end{proof}

\end{document}